\documentclass[manuscript,nonacm]{acmart}
\usepackage{longtable}
\usepackage{array}
\usepackage{xurl}
\setcopyright{none}
\renewcommand{\footnotetextcopyrightpermission}[1]{}
\title{Whose Taste Is It Anyway? How Visual Preference Models Represent Individuals}
\author{Selin Dursun}
\authornote{These authors contributed equally to this work.}
\affiliation{\institution{Augmentation Company}\city{San Francisco}\state{California}\country{United States}}
\email{selin@theaugmentation.co}

\author{Mian Irtiza Aftab}
\authornotemark[1]
\affiliation{\institution{Augmentation Company}\city{San Francisco}\state{California}\country{United States}}
\email{irtiza@theaugmentation.co}

\author{Safi Ullah}
\authornotemark[1]
\affiliation{\institution{Augmentation Company}\city{San Francisco}\state{California}\country{United States}}
\affiliation{\institution{Information Technology University}\city{Lahore}\country{Pakistan}}
\email{safi@theaugmentation.co}

\author{Dünya Baradari}
\authornotemark[1]
\affiliation{\institution{Augmentation Company}\city{San Francisco}\state{California}\country{United States}}
\affiliation{\institution{MIT Media Lab}\city{Cambridge}\state{Massachusetts}\country{United States}}
\email{dunya@theaugmentation.co}
\email{dunya@mit.edu}

\author{Pattie Maes}
\affiliation{\institution{MIT Media Lab}\city{Cambridge}\state{Massachusetts}\country{United States}}
\email{pattie@media.mit.edu}
\renewcommand{\shortauthors}{Dursun et al.}

\authorsaddresses{}
\makeatletter
\def\@currentauthors{}
\def\@currentaffiliations{}
\let\@mktitle@i\@mktitle@iii
\def\@titlefont{\LARGE\rmfamily\bfseries}
\def\@mkauthors@i{
  \global\setbox\mktitle@bx=\vbox{\unvbox\mktitle@bx
    \centering\normalfont
    \begin{tabular}{c}
    \fontsize{10}{12}\selectfont Selin Dursun\textsuperscript{1,*}\quad Mian Irtiza Aftab\textsuperscript{1,*}\quad Safi Ullah\textsuperscript{1,2,*}\\[0.3em]
    \fontsize{10}{12}\selectfont Dünya Baradari\textsuperscript{1,3,*}\quad Pattie Maes\textsuperscript{3}\\[0.6em]
    \small\textsuperscript{1}Augmentation Company, San Francisco, California, United States\\
    \small\textsuperscript{2}Information Technology University, Lahore, Pakistan\\
    \small\textsuperscript{3}MIT Media Lab, Cambridge, Massachusetts, United States\\[0.4em]
    \footnotesize selin@theaugmentation.co, irtiza@theaugmentation.co, safi@theaugmentation.co\\
    \footnotesize dunya@theaugmentation.co, dunya@mit.edu, pattie@media.mit.edu
    \end{tabular}\par\medskip}}
\makeatother

\makeatletter
\@ifundefined{hyxmp@parse@acmart}
  {\PackageError{taste-preprint}{Unsupported hyperxmp metadata integration}{Review the preprint metadata policy before building.}}
  {\let\hyxmp@parse@acmart\relax}
\makeatother

\hypersetup{keeppdfinfo}
\begin{document}
\begin{abstract}
Personalized visual systems must account for differences in taste while learning from limited judgments. We examine how the construction of taste profiles shapes their ability to represent individuals through secondary analyses of PAMELA aesthetic ratings, complemented by TASTE designer rankings. Personal models improve pairwise prediction over task-specific population references by 5.2 percentage points on PAMELA and 2.3 on TASTE, with benefits varying across people. Profile repeatability relates to these gains retrospectively but does not establish useful prediction of individual benefit from a short history. Regrouping identical recorded judgments into tighter comparison sets reduces both repeatability and accuracy on an unchanged test set. An exploratory evaluation with 58 PAMELA participants finds person-specific predictive information in written profiles, without detectable gains from intermediate image descriptions or explicit domain organization. We contribute an empirical account of how preference representations and evidence organization shape personalization, informing the evaluation of visual systems that act on individual taste.

\end{abstract}
\begin{teaserfigure}
\centering
\includegraphics[width=\textwidth]{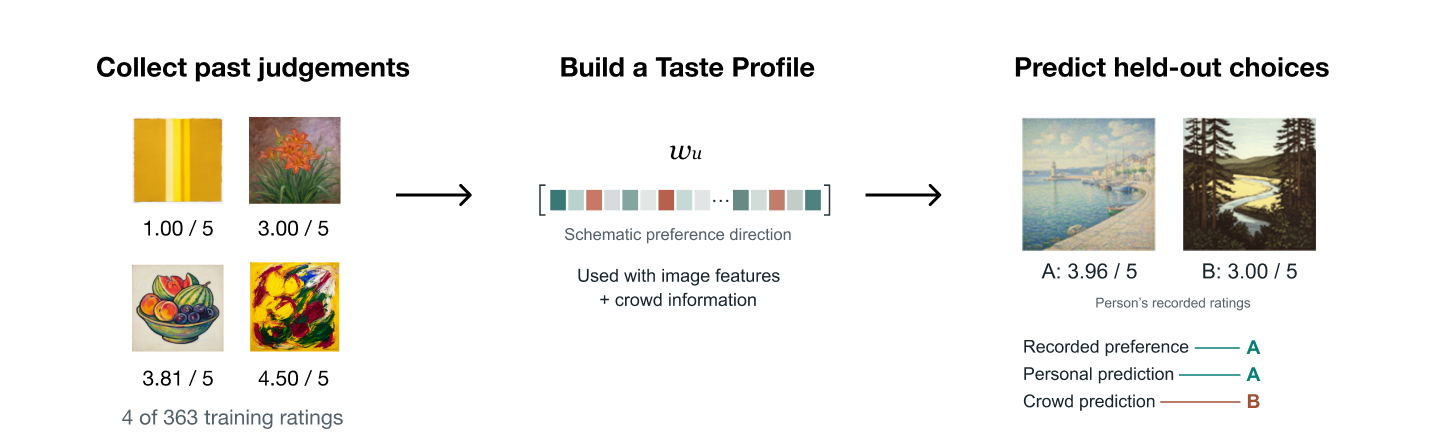}
\caption{Personal prediction illustrated with schematic training judgments and a recorded PAMELA test example. The training images, ratings, and profile vector are illustrative. In the held-out pair, the personal model matches the participant’s preference while the crowd reference does not. This success example was selected by outcome from a 121-image held-out set and is not representative of overall performance. The personal predictor uses image features, the learned preference direction, and crowd information.}
\Description{Three columns show schematic earlier image ratings, a schematic numerical profile, and one recorded held-out image pair. In that pair the person and the personal model prefer the same image while the crowd reference prefers the other. This is a selected illustration of success, not typical performance.}
\label{fig:worked-example}
\end{teaserfigure}

\maketitle

\hypersetup{keeppdfinfo,
  pdftitle={Whose Taste Is It Anyway? How Visual Preference Models Represent Individuals},
  pdfauthor={Selin Dursun, Mian Irtiza Aftab, Safi Ullah, Dünya Baradari, Pattie Maes},
  pdfpublisher={},pdfpublication={},pdfpubtype={},pdfvolumenum={},pdfissuenum={},
  pdfdoi={},pdfissn={},pdfeissn={},pdfisbn={},pdfpagerange={},
  pdfsubject={Personal visual preference modeling},
  pdfkeywords={personal visual preference models, taste profiles, preference elicitation, reliability, comparison-set design, AI-generated images}}
\clearpage
\begin{spacing}{1.15}
\makeatletter
\renewcommand{\normalsize}{\@setfontsize\normalsize{10}{12}}
\makeatother
\normalsize
\setlength{\parskip}{2pt}

\section{Introduction}\label{sec:1}

Choosing a visual design involves more than deciding whether an image is “good” in general. One designer may value restraint; another may prefer a more expressive composition. Both judgments can be meaningful even when they disagree. Systems that rank or generate visual content now act on such judgments at scale: they score candidate posters, product shots, and mood boards, and they steer image generation toward what someone is expected to like. This raises a practical question: whose preferences should determine what is shown?

The usual answer is a crowd's. Scorers for generated images are typically learned from many people's judgments at once \cite{xu2023imagereward,kirstain2023pickapic}, and a population ranking is a useful reference. It is also incomplete. Agreement with a crowd does not mean that a system represents a particular person, and work on disagreement in human-facing machine learning has argued that aggregate metrics can obscure the people a system is meant to serve \cite{gordon2021disagreement,gordon2022jury}. Personalization is one response: use someone's previous judgments to predict their choices among new candidates. Personalized aesthetics research demonstrates the value of individual feedback \cite{ren2017aesthetics,maerten2026pamela} while showing that aggregate labels represent people unequally and that the gains from personalization vary across them \cite{goree2023correct}.

Personalizing a visual system means retaining something about the person. We call what is retained a \textit{taste profile}, and the predictor that uses it a \textit{personal visual preference model}. In our primary analyses the profile is numerical: a direction in an image-feature space, learned from the person's recorded judgments, whose projection onto a new image gives that image a personal score. A profile can also be written. Recent systems extract liked and disliked attributes from a person's comments or reference images and carry that description into later generation or assessment \cite{salehi2024viper,xu2026preferthinker}. The profile is worth separating from the model that uses it. The model may also draw on population information, so the profile is what the person's own evidence adds. It is also the part a person could inspect and correct \cite{balog2019scrutable}. Whether it is a direction or a paragraph, a second question follows the first: whose taste does a fitted profile actually reflect?

The difficulty is that a profile is learned from a short history, sometimes only tens of judgments, and that history is not a neutral sample of the person's taste. It mixes stable preference with the examples that happened to be shown, the task framing, and response noise. Preference-elicitation research shows that the feedback interface shapes what people can express and the effort they perceive \cite{pommeranz2012elicitation}, and choice-design research treats the composition of alternatives as a determinant of how informative each answer is \cite{huber1996utility}. Someone who compares four near-identical variants can express fine distinctions but not broad ones. Asking for more judgments costs effort, and a longer history is not automatically more informative for every person or task. Average gains therefore do not say, for a given person with a given history, how much a personal model will help them.

A natural diagnostic is to ask whether the profile is stable: fit it to separate samples of the person's judgments and check whether the same direction comes back. We call this preference-direction reliability. It is tempting to read a low score as a fact about the person, and recommender research has treated rating variability as a limit on attainable accuracy \cite{said2012noise,bellogin2014barrier}. But the score also depends on the representation being fitted and on how the evidence was organized, just as coherence measures in recommender systems depend on the feature space in which ratings are compared \cite{said2018coherence}. Following the distinction between a construct and its measurement \cite{jacobs2021measurement}, we treat reliability as a property of the fitted representation and the available evidence: it is neither test–retest consistency of the raw ratings nor an intrinsic trait of the person. Nor is a repeatable profile necessarily a useful one. Evaluating a taste profile therefore means holding apart three things that are easy to conflate: accuracy on a person's judgments, benefit over a population reference, and repeatability of the fitted profile.

We investigate these questions through secondary analyses of two public collections of recorded judgments, without collecting new data. TASTE contains professional designers' rankings of AI-generated graphic designs against briefs and criteria \cite{zhu2026taste}; PAMELA contains individual aesthetic ratings of AI-generated images \cite{maerten2026pamela}. On PAMELA, three numerical-profile analyses estimate personalization benefit over a crowd reference; relate preference-direction reliability to that benefit, both retrospectively and from a short 40-rating history; and regroup identical training images and ratings into random or visually similar comparison sets while holding the test set fixed. The regrouping isolates what the model recovers from the organization of its evidence, separately from any change in human judgments or test difficulty. An exploratory extension asks whether person-specific predictive information survives in written profiles. TASTE complements these analyses with evidence of personalization benefit and a supporting retrospective reliability association. The tasks and population references differ, so we interpret each result within its information setting. Figure~\ref{fig:worked-example} illustrates the task for one PAMELA participant with a held-out pair selected by outcome rather than as typical performance: the personal model follows the person where the crowd does not.

\subsubsection*{Research questions}

We address three research questions through the recorded judgments:

\begin{itemize}
\item \textbf{RQ1. Personalization benefit.} To what extent does a person's judgment history improve prediction beyond a population reference, and how does that benefit vary across people?
\item \textbf{RQ2. Profile repeatability and its predictive limits.} How is the repeatability of a fitted taste profile related to personalization benefit, and how well can a short history anticipate that benefit for an individual?
\item \textbf{RQ3. Comparison construction.} How does grouping the same recorded judgments into different comparison sets affect profile repeatability and held-out prediction?
\end{itemize}

The exploratory extension of RQ1 examines whether written profiles retain person-specific predictive information and whether their construction, from rated images directly or from intermediate image descriptions, affects held-out prediction. It evaluates profile fidelity, not the repeatability diagnostic in RQ2.

\subsubsection*{Contributions}

The paper contributes an empirical account of how personal judgments, population references, and the organization of evidence shape a taste profile. We evaluate what personal information the profile retains, how repeatably it can be recovered, and what predictive benefit it supports. Taken together, these analyses connect the evaluation of a personal model to the choices through which the person is represented:

\begin{enumerate}
\item \textbf{Evidence of personal benefit in two visual-judgment settings.} Personal models improve pairwise accuracy over task-specific population references by 5.2 percentage points for PAMELA aesthetic ratings and 2.3 points for TASTE designer rankings, with benefit varying across people. The exploratory written-profile evaluation identifies person-specific predictive information relative to non-personalized and wrong-person controls, without establishing an advantage over rated-image conditioning or matched numerical references.
\item \textbf{An evaluation of profile repeatability and its predictive limits.} Repeatability is associated with benefit retrospectively, but the association weakens with a short history and the tested diagnostic does not establish useful benefit prediction for held-out people. Low-scoring people often still benefit.
\item \textbf{A controlled account of comparison grouping as a measurement choice.} Regrouping identical images and ratings changes profile repeatability and fixed-test prediction, showing why apparent instability must be interpreted in relation to how evidence is organized before it is attributed to the person.
\end{enumerate}

These analyses evaluate what a taste profile retains and predicts from recorded judgments. Continued adaptation, and the owner's ability to inspect and correct the profile, remain to be evaluated (§\ref{sec:5.5}).

\section{Related Work}\label{sec:2}

\subsection{Representing Individuals: User Models and Preference Profiles}\label{sec:2.1}

A user model determines which aspects of a person a system can act on. In a movie recommender, for example, a broad preference for a genre may need to accommodate particular combinations of attributes and exceptions. Research on scrutable user models treats these representations as something people should be able to inspect and influence \cite{kay2013scrutiny}. Balog et al. \cite{balog2019scrutable} make this idea concrete through readable statements about movie preferences, including conditions and exceptions. Rejecting a statement changes the underlying model, giving people a way to correct the account on which their recommendations depend.

Natural-language profiles extend this approach by expressing preferences in free-form descriptions. Radlinski et al. \cite{radlinski2022profiles} propose separating the task of constructing such a profile from that of recommending items using it. Ramos et al. \cite{ramos2024profiles} put this separation into practice: they summarize reviews into profiles, then use the profiles to predict movie and hotel ratings. Their experiments show competitive prediction and changes in recommendations following simulated profile edits. The profile thus becomes both an input to prediction and a possible means of control, although simulated edits leave open how effectively people can correct their own profiles.

Recent personal agents explore how much of someone's behavior such representations can capture. Park et al. \cite{park2026agents} build agents from individuals' interviews and surveys, comparing predictions of held-out responses with people's own response consistency over time. The evidence used to represent a person remains consequential: Kuric et al. \cite{kuric2026distorted} find systematic discrepancies between persona-based simulations and audiences' visual-design preferences. Visual-generation benchmarks also evaluate whether content plausibly fits a persona \cite{abdal2026turing} or reflects questionnaire profiles and preferred images \cite{wu2026pipbench}. Their use of synthetic personas or agent-generated preferences alongside other evidence makes the evaluation target especially important: plausible fit to a description and agreement with a person's recorded choices establish different kinds of fidelity.

The ambition of a human digital twin extends this relationship over time. Definitions vary, but the definition proposed by Lauer-Schmaltz et al. \cite{lauer2024twin} incorporates synchronization and feedback between a person and their digital counterpart. This makes updating the representation part of its purpose, alongside predicting from it. For preference models, this longer-term ambition motivates evaluating what a profile captures before studying how it develops through interaction.

\subsection{Visual Taste and Personalized Aesthetic Judgment}\label{sec:2.2}

An image can be appealing, faithful to a prompt, and convincing in its details to different degrees. Systems trained on human judgments give these qualities a computational form: ImageReward \cite{xu2023imagereward} and PickScore \cite{kirstain2023pickapic} learn shared image scorers for evaluating or selecting generated images, while Multi-dimensional Preference Score \cite{zhang2024multidimensional} distinguishes aesthetics, prompt alignment, detail quality, and overall assessment. These approaches specify what is being judged; personal modeling also attends to who is judging.

Disagreement is a meaningful feature of aesthetic judgment. People can differ from one another while remaining consistent in their own responses, as comparisons of natural and human-made visual domains illustrate \cite{vessel2018taste}. Jury Learning \cite{gordon2022jury} carries this concern into subjective machine learning by modeling individual annotators and allowing practitioners to specify whose predicted judgments contribute to a collective decision. In personalized aesthetics, Goree et al. \cite{goree2023correct} show that aggregate labels represent people unequally. Their tested few-shot personalization also increases performance variability across people, underscoring that an average score can conceal differences in whose taste a model captures.

Personal-aesthetics methods generally combine shared visual knowledge with evidence about an individual. Ren et al. \cite{ren2017aesthetics} learn how someone's ratings depart from a generic aesthetic predictor, using image content and aesthetic attributes. Subsequent approaches make this adaptation possible with few ratings by learning a shared starting model \cite{zhu2022metalearning}, or combine models trained on different aesthetic and image-quality tasks \cite{yun2024customization}. Ryu and Yanaka \cite{ryu2026aesthetics} show that even simple linear predictors fitted to frozen vision–language model features can capture individual preferences in photographs and artworks. Their comparison of personal and generic training scores helps isolate the value of knowing who supplied the ratings.

The settings in which these preferences are studied also shape their meaning. PARA \cite{yang2022para} and LAPIS \cite{maerten2025lapis} provide personal ratings and rich annotations for photographs and artworks; PAMELA \cite{maerten2026pamela} extends personal assessment to generated images and uses learned preferences to guide generation. In professional design, preferences encompass priorities such as information density and decoration versus utility. DesignPref \cite{peng2025designpref} documents these differences among designers and finds improved binary choice prediction after personal fine-tuning. Related work uses a bank of prior designers' judgments for adaptive UI personalization \cite{peng2026interfaces}. TASTE \cite{zhu2026taste} places judgments within design briefs and records them against multiple criteria, preserving the purpose for which a graphic is being assessed.

A rating alone leaves much of the reasoning behind a preference unstated. Someone may like an image's palette while disliking its style. ViPer \cite{salehi2024viper} gives people a way to express that distinction through comments on example images. A model trained on synthetic preference–comment pairs extracts liked and disliked attributes, such as color, texture, and style. These attributes then guide Stable Diffusion toward preferred qualities and away from disliked ones alongside each new prompt. The profile can be reused across prompts, carrying an account of the person's preferences into later generation.

Other systems reconstruct such an account from interaction histories or reference images. ImageGem \cite{guo2025imagegem} uses histories of interactions with generated images and customized models. PreferThinker \cite{xu2026preferthinker} infers preferred and non-preferred visual elements from reference images before using that profile to explain and assess candidates. PIGReward \cite{lee2025reward} reasons from reference preferences to construct evaluation dimensions tailored to the person. Here, an interpretation of what the person values mediates between earlier evidence and a new assessment.

\subsection{Eliciting Preferences: Feedback, Context, and Comparison Design}\label{sec:2.3}

Learning someone's preferences begins with questions they can answer. An unfamiliar movie may be informative to a recommender but difficult for a newcomer to rate. Early elicitation studies address this tension between informativeness and familiarity \cite{rashid2002preferences}, and examine how to share the choice of rating items between user and system \cite{mcnee2003interfaces}. Pommeranz et al. \cite{pommeranz2012elicitation} further show that people's preferences for feedback methods depend on expressiveness, familiarity, and whether they have an opinion about the items. Collecting useful feedback therefore involves designing the opportunity to express a preference.

Adaptive elicitation builds on each answer to decide what to ask next. Ren et al. \cite{ren2017aesthetics} select images using aesthetic diversity and observed departures from generic ratings. In UI personalization, Peng et al. \cite{peng2026interfaces} initially represent a newcomer through a weighted combination of prior designers' preferences. Each answer changes those weights; subsequent comparisons distinguish among the remaining possibilities. Their study combines a written profile with adaptive judgments and evaluates selections with new designers. Interaction design also affects the cost of each answer. Koyama et al. \cite{koyama2017linesearch} use successive slider choices for visual-design optimization, revealing a trade-off between progress per query and the time needed to respond.

Asking about groups of items changes what people can compare. Loepp et al. \cite{loepp2014choice} let users choose between item sets derived from collaborative ratings, reporting benefits in perceived control and effort over automated recommendations. Chang et al. \cite{chang2015groups} find that rating item groups leads to faster onboarding and greater recommendation satisfaction than an item-rating baseline. The composition of a comparison matters too: choice-design research shows why alternatives can be more informative when neither is predictably dominant \cite{huber1996utility}. Bıyık et al. \cite{biyik2020questions} refine this intuition in active robot reward learning by distinguishing uncertainty about the person's preferences from uncertainty in how that person will answer. A comparison can challenge the learner without making the choice needlessly difficult for the respondent.

These interactions take place within preferences that may themselves depend on the situation. Research on preference construction explains how recurring contexts can produce stable choices even when preferences are formed during a decision \cite{bettman2008construction}. Aesthetic appreciation likewise involves both shared and domain-specific processes \cite{jacobsen2017domains}, while temporal recommender models account for changes in preferences and rating behavior over time \cite{koren2009temporal}. What a profile captures consequently depends on when, where, and how its evidence was elicited.

\subsection{Evaluating Personal Models: Fidelity, Reliability, and Benefit}\label{sec:2.4}

A model can predict someone's choices accurately when that person's preferences largely match the crowd. Knowing their personal history may add little. A profile can also be repeatable without improving those predictions. Accuracy, personalization benefit, and reliability therefore describe different achievements. Measurement theory makes a related distinction: a measure can be reliable without adequately capturing the construct it is intended to represent \cite{jacobs2021measurement}. For taste profiles, repeated agreement is evidence about the representation and the procedure used to learn it.

Consistency also has several meanings within the literature. Disagreement Deconvolution \cite{gordon2021disagreement} separates stable differences between annotators from variability in their responses, preserving disagreement that cannot be explained by response noise. Chen et al. \cite{chen2022typicality} examine taste typicality, or how closely someone's ratings follow other people's average ratings. Typicality is related across images and environmental sounds even after accounting for repeated-response consistency. Someone's agreement with the crowd and their consistency with themselves are thus distinct properties.

Recommender research connects response consistency to the predictability of ratings. The “magic barrier” literature treats rating variability as a limit on attainable accuracy \cite{said2012noise,bellogin2014barrier}. Said and Bellogín \cite{said2018coherence} estimate coherence from ratings of items that share features, such as movie genres, and relate it to recommendation error. Their formulation permits item embeddings or latent factors as well as explicit attributes, and its coherence measures can be computed from training data alone. It makes a further measurement choice visible: assessing coherence requires specifying the feature space in which ratings are compared. The resulting estimate reflects that organization as well as the ratings themselves.

Evaluation must also establish how far a finding travels. LAPIS \cite{maerten2025lapis} reports substantially weaker performance when users as well as images are held out. XPASS-Vis \cite{hayashi2026xpass} finds that associations between user characteristics and adaptation gains seldom generalize across domain pairs. Work on language-preference personalization similarly examines accuracy alongside minority-user fairness and adaptation to newcomers \cite{dong2025reality}. These studies show why evidence of successful personalization needs to specify the people and conditions to which it applies.

The experience of using a personal system adds another dimension. Knijnenburg et al. \cite{knijnenburg2012experience} connect recommender properties to users' perceptions, experience, and behavior. Their framework places prediction within the interaction it enables, where perceived relevance, effort, and control help explain whether a recommendation system is useful to its users.

\section{Methods}\label{sec:3}

\begin{figure}[htbp]
\centering
\includegraphics[width=\linewidth,height=.66\textheight,keepaspectratio]{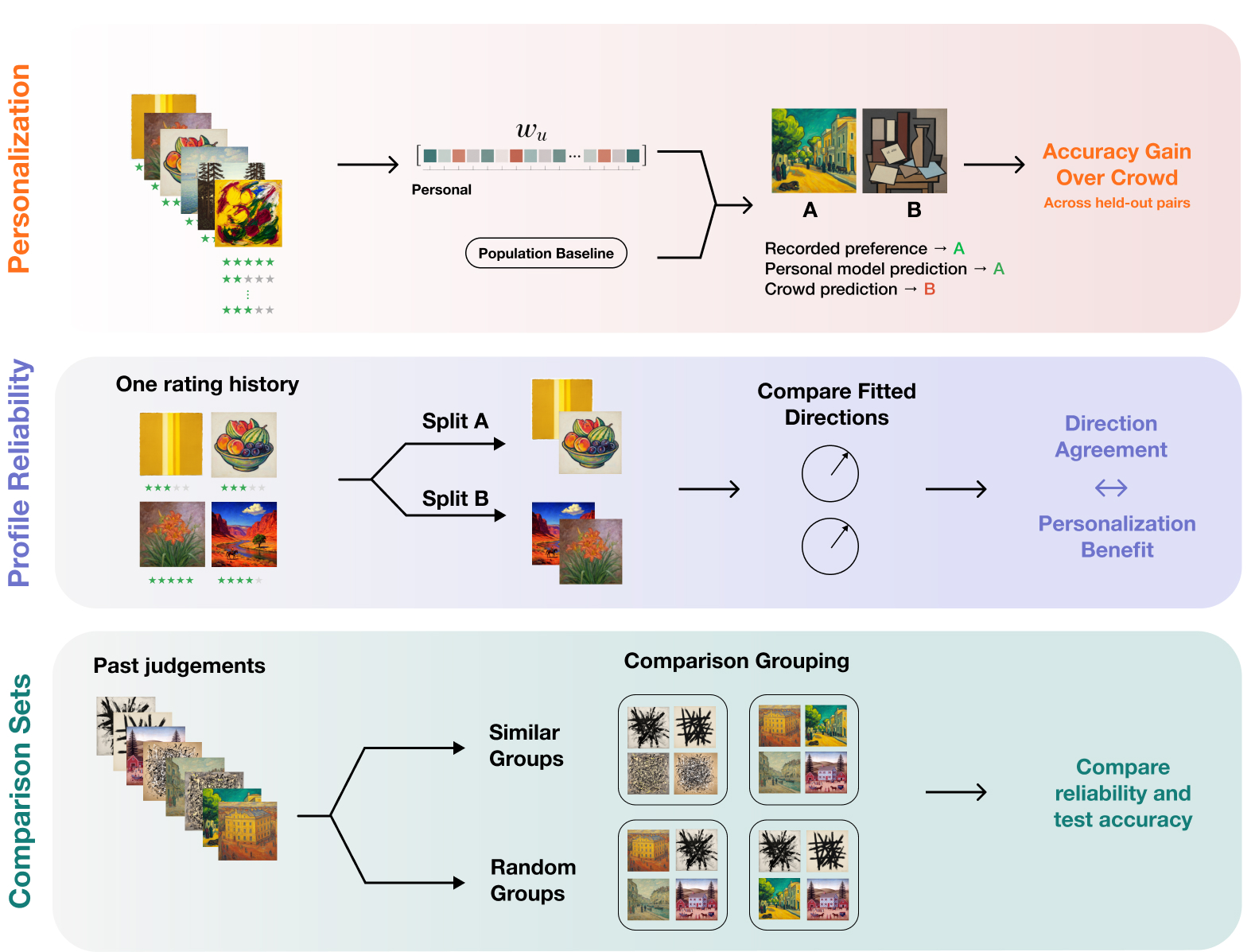}
\caption{Overview of the three numerical-profile analyses: personalization benefit over a task-specific population reference, preference-direction reliability and its association with benefit, and fixed-test regrouping of identical recorded judgments. Held-out judgments belong to the target person; PAMELA's crowd reference can use other people's ratings of those images. Row B depicts PAMELA; the supporting TASTE association is retrospective with record overlap. The natural-language profile extension is not shown. In PAMELA, the reliability diagnostic uses crowd-residual directions, distinct from the own-rating direction used by the personal predictor. Ratings, vector colors, direction glyphs, and example predictions in this overview are schematic.}
\label{fig:1}
\Description{Three rows depict separate analyses. Personal and population predictions are compared on held-out target judgments. Agreement between fitted directions is associated with predictive benefit. Random and tight groupings reuse 240 training images and ratings and the same 60 test images. Arrows between analyses are absent because these are separate studies.}
\end{figure}

We conducted secondary analyses of recorded human judgments, without recruiting new participants or collecting additional responses. The prediction task is to recover a person's ordering of held-out images from their training judgments. Three numerical-profile analyses assess personalization benefit, preference-direction reliability, and the effects of comparison-set construction (Figure~\ref{fig:1}). An exploratory extension compares natural-language profiles with direct rated-image conditioning (§\ref{sec:3.7}).

We distinguish accuracy, agreement with a person's recorded ordering; personalization benefit, the improvement over a specified population reference; and direction reliability, agreement between numerical taste profiles fitted to separate samples of judgments. A profile can be repeatable without being useful, so we evaluate reliability and benefit separately.

\subsection{Datasets and judgment tasks}\label{sec:3.1}

\begin{figure}[htbp]
\centering
\includegraphics[width=\linewidth,height=.66\textheight,keepaspectratio]{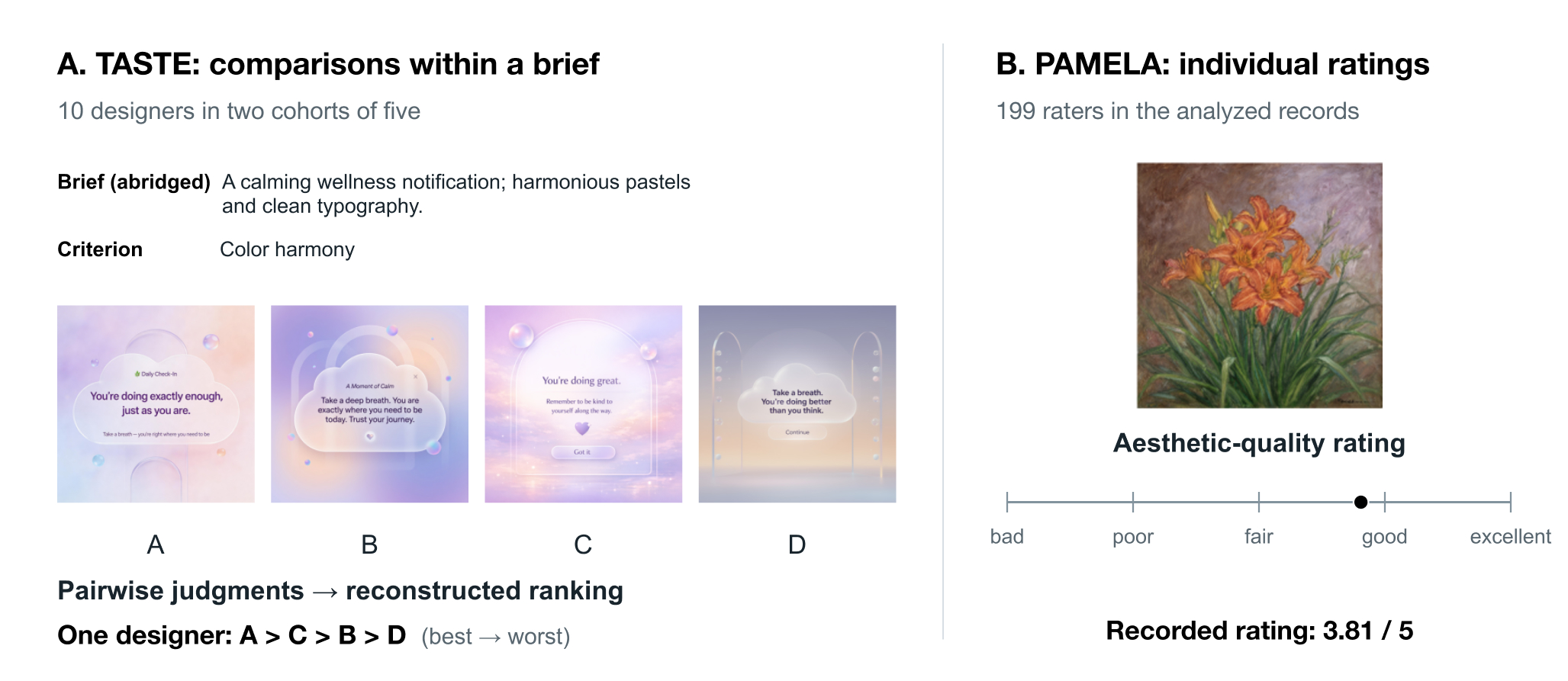}
\caption{Judgment tasks in TASTE and PAMELA, illustrated with original source images and recorded judgments. TASTE designers compare designs for a brief and criterion; the released rankings aggregate those comparisons. PAMELA participants rate individual images for aesthetic quality. Our pairwise evaluation reconstructs preferences from the recorded judgments. This is a task reconstruction rather than a screenshot of either collection interface.}
\label{fig:2}
\Description{Left: four pastel wellness designs for a Color Harmony brief, with one recorded designer ranking A, C, B, D from best to worst. Right: a flower painting rated 3.81 out of 5 on an aesthetic-quality scale from bad to excellent.}
\end{figure}

TASTE \cite{zhu2026taste} records professional designers' judgments of AI-generated graphic designs against a brief and a criterion. Pairwise choices yield a ranking of four candidate designs (Figure~\ref{fig:2}). Ten designers belong to two disjoint cohorts of five: one addresses aesthetic criteria and the other description fidelity. The nine criteria yield 45 designer–criterion units, not 45 independent people. The analyzed release contains 160 distinct briefs; different criterion records can refer to the same brief and images. The track comparison is therefore not a within-person test of aesthetics versus fidelity.

PAMELA \cite{maerten2026pamela} records aesthetic ratings of images presented individually. The analyzed records contain 69,904 ratings from 199 people on 5,077 AI-generated images. We reconstruct pairwise preferences from unequal ratings. Different analyses require different amounts of rating history (Table~\ref{tab:1}); these overlapping subsets favor people with more recorded judgments and are not independent participant cohorts.

\begin{table}[htbp]
\centering\footnotesize\setlength{\tabcolsep}{4pt}
\caption{Datasets, analysis units and training/evaluation evidence. All rows reuse recorded judgments. “Hidden” refers to the target person's judgments; the PAMELA population reference can use other people's ratings of those images.}\label{tab:1}
\begin{tabular}{>{\raggedright\arraybackslash}p{0.207\linewidth}>{\raggedright\arraybackslash}p{0.189\linewidth}>{\raggedright\arraybackslash}p{0.252\linewidth}>{\raggedright\arraybackslash}p{0.252\linewidth}}
\toprule
Analysis / corpus & Participants and units & Training evidence & Evaluation evidence \\
\midrule
Personal prediction: TASTE & 10 designers; 45 designer–criterion units & 75\% of brief groups; personal and other-designers' models fitted separately & Remaining 25\%; shared-image briefs stay together \\
Personal prediction and reliability: PAMELA & 152 people with at least 120 usable ratings & 75\% of each person's images; training halves supply the reliability diagnostic & Remaining 25\% of that person's images \\
Short-history reliability pilot: PAMELA & 93 people with at least 240 ratings & 40 pilot ratings for the diagnostic; those 40 plus 160 further ratings for the final predictor & 40 hidden ratings \\
Comparison-set construction: PAMELA & 87 people with at least 300 ratings & The same 240 images and ratings, regrouped into sets of four & The same 60 hidden images across grouping conditions \\
Natural-language profiles: PAMELA & 58 people, excluding extension development/preflight participants & 40 images and ratings: 20 architecture and 20 landscape & 40 hidden images; 20 disjoint within-domain pairs, shared across conditions \\
\bottomrule
\end{tabular}
\end{table}

\subsection{Preference representations and reference models}\label{sec:3.2}

We encode images with frozen Qwen3-VL-Embedding-2B features, without fine-tuning on the preference data. A numerical taste profile is a direction in this feature space; its projection onto an image representation defines the personal score. On TASTE, the direction aggregates contrasts between higher- and lower-ranked designs within training briefs. On PAMELA, image features are weighted by the participant's ratings centered on their training mean. Appendix \ref{sec:B.1}–\ref{sec:B.2} specifies the feature construction and estimators.

The two datasets require different population references. TASTE's reference is learned from the other four designers' mean training ranks, within the same cohort and criterion; it does not see their judgments of held-out briefs. PAMELA's reference uses other people's ratings of the evaluation images, excluding the target person. PAMELA therefore tests prediction within an existing crowd-rated catalog, rather than prediction for entirely new images without crowd evidence.

The primary PAMELA predictor combines the personal score with the crowd score. Training-only validation selects their relative weight. A generic-quality control follows the same procedure but learns from crowd ratings of the person's training images instead of that person's ratings. This tests what the individual's labels add beyond the specified control. TASTE's primary comparison uses separate personal and population directions, without this blend. Catalog-based feature centering and score standardization are also part of the PAMELA setup; neither uses hidden target ratings (Appendix \ref{sec:B.1}–\ref{sec:B.3}).

\subsection{Evaluation metrics and statistical analysis}\label{sec:3.3}

Pairwise accuracy measures agreement between the predicted and recorded image ordering. TASTE contributes six pairs per held-out brief; PAMELA contributes pairs with unequal held-out ratings. Accuracy is computed within participant or designer–criterion unit before aggregation. Personalization benefit is the paired difference between personal and reference accuracy, reported in percentage points.

In the numerical-profile analyses, training/test splits are repeated, and estimates are averaged within person or unit. We report 95\% bootstrap confidence intervals by resampling people, retaining their repeated splits together. For TASTE's main benefit estimate, we resample designers with all their criteria together; uncertainty remains conditional on the observed shared stimuli. The main comparisons use three PAMELA splits and five TASTE splits. The natural-language extension instead uses one frozen split per person (§\ref{sec:3.7}). Exact seeds, tie handling, tuning, and resampling procedures are given in Appendix \ref{sec:B.3} and, for the natural-language extension, Appendix \ref{sec:B.8}.

Hidden target judgments are excluded from fitting and tuning. Crowd references exclude the target; donor references also exclude the donor. A check that perturbed hidden target ratings left audited fitted quantities unchanged for all 152 people supports this separation in the main PAMELA analysis. It does not establish that every possible information dependency has been eliminated.

\subsection{Preference-direction reliability}\label{sec:3.4}

We estimate preference-direction reliability as the cosine similarity between directions fitted to separate halves of a participant's training judgments. This measures the repeatability of the fitted representation under resampling, rather than test–retest consistency of the original ratings or an intrinsic participant trait.

For PAMELA, the diagnostic first subtracts the crowd rating from each personal rating, then centers these differences separately within each half. It measures repeatability of a crowd-relative direction, which differs from the own-rating direction used by the personal predictor. We also test a diagnostic without the crowd subtraction. This distinction matters to interpreting the association, not only to implementing the model.

The retrospective analysis estimates the association between training-history reliability and held-out benefit across participants. The short-history pilot estimates this association using only 40 ratings for the diagnostic. For 93 people, we replay a 40-rating pilot, 160 further training ratings, and 40 hidden ratings. The final predictor uses all 200 training ratings. Five replay streams vary the partition; we compute correlations across people within each stream, then average them, retaining each person's streams together in resampling. Prediction of benefit for held-out participants is evaluated separately from the descriptive association.

TASTE supplies supporting retrospective evidence, using split-half scores from the full 80-brief record per designer–criterion unit. That diagnostic can overlap briefs used to evaluate the separately fitted predictors; it is not an independent pilot validation. Appendix \ref{sec:B.4} gives the exact constructions and the follow-up analysis of diagnostic and evaluation depth.

\subsection{Comparison-set construction}\label{sec:3.5}

For each of 87 PAMELA participants, we hold 240 training images, their recorded ratings, and a 60-image test set fixed. We arrange the training images into sets of four, either randomly or with nearby images in the feature representation. The tight condition draws companions from a 1\% nearest-neighbor window. We then learn from the rating contrasts within each set. The comparison is repeated over three splits, with paired differences averaged within person.

This analysis uses within-set rating-weighted directions for prediction and for split-half reliability. It uses neither the crowd-relative diagnostic nor the crowd blend from the primary PAMELA analysis. Thus, it isolates the effect of grouping for this estimator while keeping the evaluation task unchanged (Appendix \ref{sec:B.5}).

The original ratings remain fixed; participants do not judge the newly constructed sets. The manipulation therefore concerns comparison-set construction in the analysis, not the effect of a redesigned interface on human responses.

\subsection{Robustness and exploratory analyses}\label{sec:3.6}

We examine alternative image encoders, prediction methods, and amounts of crowd information, as well as people with shorter histories. Exploratory analyses also examine context-specific profiles, rating allocation, multiple directions, and borrowing information across criteria. Their designs are specified in Appendix \ref{sec:B.6}–\ref{sec:B.7}, with results in Appendix \ref{sec:C.4}–\ref{sec:C.7}.

The project began with the hypothesis that personalization would matter more on aesthetic than description-fidelity criteria. Reliability, grouping, and robustness analyses were developed as the limitations of that distinction became apparent. The final analysis set is therefore not presented as fully preregistered. The reported main results use the corrected target-label and donor-reference procedures described above. The materials described in Appendix \ref{sec:A} separate those outputs from the historical exploratory analyses.

\subsection{Natural-language preference modeling}\label{sec:3.7}

This exploratory extension compared direct conditioning on rated images with prediction from natural-language taste profiles. We evaluated two profile-construction procedures and the predictive difference associated with replacing the image history with a profile. The evaluation target was agreement with recorded human judgments.

The evaluation included 58 PAMELA participants, excluding those used in this extension's development or earlier preflight checks. Each person contributed 40 training and 40 hidden images, balanced between architecture and landscape. Twenty disjoint pairs of hidden images tested prediction within these domains. All conditions used the same frozen target-person splits and candidate pairs/order, receiving only their specified evidence; the person's hidden ratings were reserved for scoring. The model, prompts, sampling and scoring procedures were fixed before this evaluation; development accuracy is not reported as evaluation evidence.

The three conditions use the same vision-language model without fine-tuning:

\begin{itemize}
\item \textbf{Rated-image conditioning (I)} supplies all 40 rated training images with each candidate pair.
\item \textbf{Image-derived profile (P)} first synthesizes a natural-language profile directly from those images and ratings.
\item \textbf{Description-derived profile (D)} instead describes each training image independently, then synthesizes the profile from these descriptions and the participant's ratings.
\end{itemize}

In P and D, a fresh prediction request receives only the profile and candidate images. D changes the evidence used for profile construction; it is not a text-only candidate predictor.

The primary contrasts were D\ensuremath{-}P for profile construction and P\ensuremath{-}I for history-to-profile compression. Wrong-person and non-personalized controls assessed participant-specific predictive information; an explicitly domain-organized profile and matched numerical predictors provided supporting comparisons. Accuracy was averaged equally across domains within participant, then across participants; paired intervals used 10,000 participant-bootstrap resamples without multiplicity adjustment. Human ties were excluded without replacement, model ties received half credit, and persistent invalid outputs received zero credit. Profile comprehension and the effects of user edits were not measured. Appendix \ref{sec:B.8} specifies the controls, prompts and failure handling.

\section{Results}\label{sec:4}

We report personalization benefit, its association with preference-direction reliability, the effects of comparison-set construction, and the exploratory natural-language profile evaluation. Appendix \ref{sec:C} provides detailed estimates, controls, and supporting analyses. All intervals in this section are 95\% bootstrap confidence intervals.

\subsection{Personalization benefit}\label{sec:4.1}

\begin{figure}[htbp]
\centering
\includegraphics[width=\linewidth,height=.66\textheight,keepaspectratio]{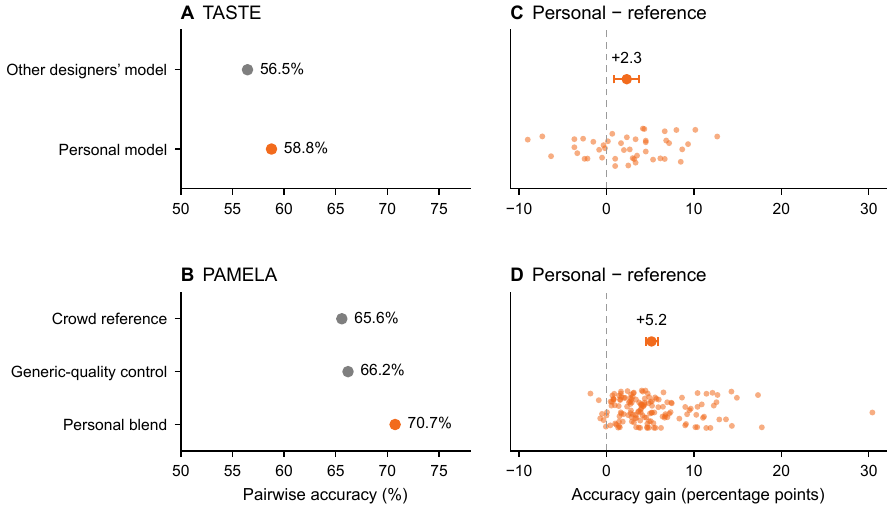}
\caption{Personalization benefit on TASTE and PAMELA. Left (A, B): mean pairwise accuracy for the personal model and each task's population reference on TASTE (A) and PAMELA (B); PAMELA's personal model is the personal blend, and its panel also includes the generic-quality control. Right (C, D): unit/person gains with means and 95\% confidence intervals on a shared axis: +2.3 [0.86, 3.76] percentage points on TASTE (C) and +5.2 [4.48, 5.87] on PAMELA (D). TASTE uncertainty clusters by designer; PAMELA resamples people after averaging splits. Vertical jitter only separates points. The tasks and references differ.}
\label{fig:3}
\Description{Personal accuracy is 58.8\% versus 56.5\% on TASTE and 70.7\% versus 65.6\% on PAMELA; the generic-quality control is 66.2\%. Right-hand panels show variation in individual gains around positive means of 2.3 and 5.2 percentage points. Both mean-gain confidence intervals exclude zero.}
\end{figure}

On PAMELA, personal models improve pairwise accuracy over the crowd reference by 5.2 percentage points [4.5, 5.9], with positive gains for 145 of 152 people (Figure~\ref{fig:3}). The personal predictor also exceeds the generic-quality control by 4.6 points [3.9, 5.3]. This contrast supports the predictive value of the participant's ratings beyond the specified quality control; it does not identify separate causal contributions of personal taste and image quality.

On TASTE, mean accuracy rises from 56.5\% for the other-designers' model to 58.8\% for the personal model. The mean gain is 2.3 percentage points [0.9, 3.8], using a designer-clustered interval; 31 of 45 designer–criterion units improve. The 45 units come from only ten designers, and the interval is conditional on the observed stimuli. Appendix \ref{sec:C.1} gives the estimates at their full reported precision and the alternative unit-level interval.

The results support individual histories under both information settings. Their magnitudes are not a ranking of the datasets: PAMELA has crowd ratings of evaluation images, whereas TASTE learns its reference from training briefs. Neither average gain establishes whether personalization is worth the interaction effort for a particular person; that effort was not measured.

\subsection{Reliability and prediction of personalization benefit}\label{sec:4.2}

\begin{figure}[htbp]
\centering
\includegraphics[width=\linewidth,height=.66\textheight,keepaspectratio]{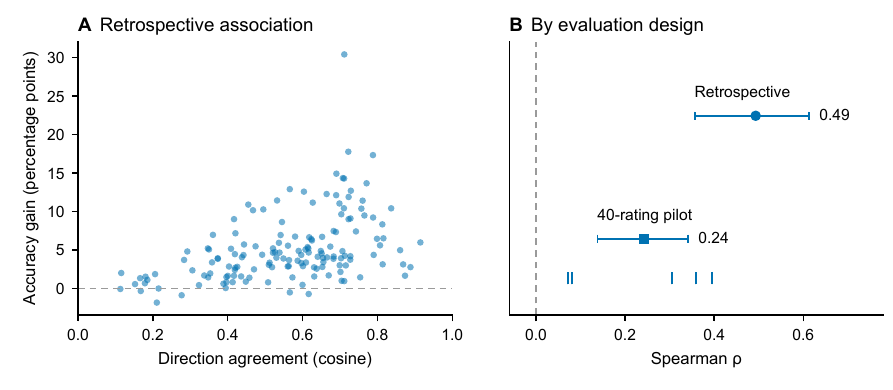}
\caption{Preference-direction reliability and personalization benefit on PAMELA. A: retrospective association across 152 people after averaging splits. B: retrospective Spearman rho .49 versus mean 40-rating-pilot rho .24 across 93 people, with 95\% person-bootstrap intervals; ticks show the five stream correlations. Participants, training/test sizes and aggregation differ, so the contrast does not isolate diagnostic budget. The pilot score-only model has negative out-of-person R-squared (\ensuremath{-}.024).}
\label{fig:4}
\Description{Panel A: retrospective direction agreement and accuracy gain have a positive association, rho .49. Panel B: the retrospective interval is approximately .36 to .61 and the pilot interval .14 to .34 around a mean of .24. Five pilot-stream ticks vary from .07 to .40. These are different evaluation designs.}
\end{figure}

On PAMELA, crowd-relative direction reliability is positively associated with personalization benefit (Spearman \ensuremath{\rho} = .49 [.36, .61], 152 people; Figure~\ref{fig:4}). The association is weaker when the diagnostic uses only the participant's own ratings without subtracting the crowd reference. The finding is therefore specific to the evaluated representation and reference procedure.

For the 40-rating pilot, the association is .24 [.14, .34] across five replay streams involving 93 people. The tested score-only model has negative out-of-person R\ensuremath{^{2}} (\ensuremath{-}.024), providing no evidence here of useful individual benefit prediction. Participants in the lowest-scoring group often still benefit from personalization. The observed association does not establish an individual eligibility criterion for personalization.

TASTE provides a supporting retrospective association (\ensuremath{\rho} = .51 [.27, .72]) across 45 designer–criterion units, using designer-clustered uncertainty. Its diagnostic uses the full brief record and can overlap prediction-evaluation records, so this is not a second prospective validation.

Follow-up analyses show that both diagnostic depth and the amount of hidden evaluation evidence affect the measured association. They caution against treating an estimated benefit as noise-free; they do not identify a universal rating budget. The full depth comparisons, diagnostic ablation, and regression results are in Appendix \ref{sec:C.2}.

\subsection{Effects of comparison-set construction}\label{sec:4.3}

\begin{figure}[htbp]
\centering
\includegraphics[width=\linewidth,height=.66\textheight,keepaspectratio]{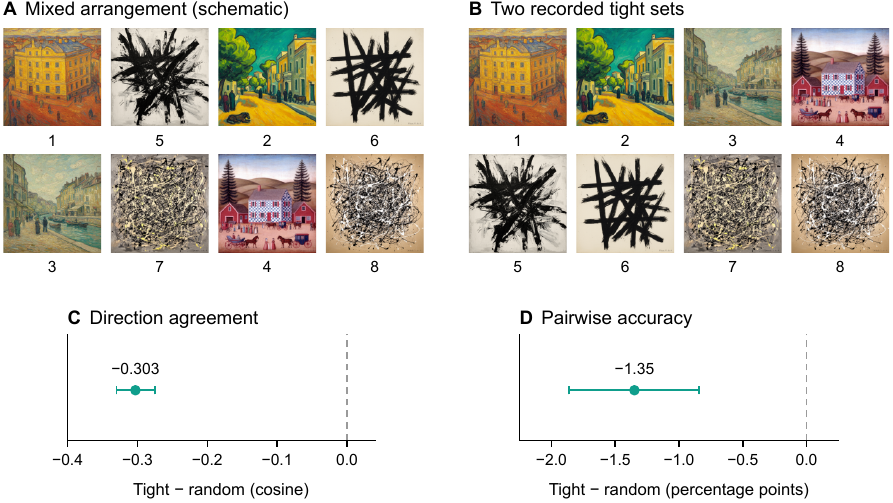}
\caption{Same PAMELA training images and ratings, regrouped (87 people). A: a schematic mixed arrangement of eight training images; B: two recorded tight sets of four. C–D: tight-minus-random changes in direction agreement (cosine) and pairwise accuracy (percentage points), with 95\% person-bootstrap intervals. The primary tight condition uses a 1\% neighbor window. Test images remain fixed; ratings were not recollected. The mixed gallery is illustrative rather than the saved random assignment.}
\label{fig:5}
\Description{Two galleries contain the same eight images arranged into mixed or visually similar sets. Separate lower axes show a decrease of .303 in cosine agreement and 1.35 percentage points in accuracy for tight versus random grouping. Both paired intervals exclude zero.}
\end{figure}

For 87 people, grouping the same 240 training images into tighter sets reduces split-half direction agreement by .303 [.275, .330] relative to random grouping (Figure~\ref{fig:5}). Accuracy on the unchanged 60-image test set also falls, by 1.35 percentage points [0.84, 1.86]. The effect varies across people: 24 of 87 improve in accuracy under tight grouping. Appendix \ref{sec:C.3} reports the signed tight-minus-random contrasts and supporting comparisons.

The two outcomes use different scales, so their numerical magnitudes cannot be compared as an effect-size ratio. This analysis also uses within-set directions rather than the crowd-relative diagnostic from §\ref{sec:4.2}. Its contribution is the controlled comparison: different groupings recover different representations from the same images and ratings, and prediction changes even when test difficulty is held fixed.

The effect on reliability occurs without changes to the participants' recorded judgments. Its interpretation is therefore limited to the organization of evidence in the fitted representation; effects on human responses to a redesigned elicitation interface remain untested.

\subsection{Robustness and exploratory findings}\label{sec:4.4}

\textbf{Estimator and reference sensitivity.} Replacing the image encoder preserves the retrospective association in the tested settings. Different prediction methods change the size of personalization benefit; the short-history diagnostic remains weak for collaborative filtering. Reducing the crowd information also weakens the pilot association. A matched-budget comparison includes people with shorter histories, but does not establish either equivalence or a reliable difference in benefit between history-depth groups. These checks qualify the primary result rather than remove its dependence on the representation and available evidence (Appendix \ref{sec:C.7}).

\textbf{Rating allocation and example selection.} The historical score-guided allocation policy does not detectably improve on uniform allocation, and the tested coverage-based example selection does not improve the blended predictor at the reported budget. These are distinct interventions with different information settings; their null findings neither establish equivalence nor rule out adaptive elicitation more generally (Appendix \ref{sec:C.5}).

\textbf{Representation complexity.} The tested domain-only models show no overall prediction advantage over global models, in a separate crowd-residual ranking task with unequal training histories. The tested multiple-direction models also fail to improve on a single direction, while cross-criterion borrowing produces a modest gain. These findings concern the specific representations and comparisons; they do not establish how many tastes a person has or rule out inspectable, context-sensitive profiles (Appendix \ref{sec:C.4}, \ref{sec:C.6}).

\subsection{Predictive fidelity of natural-language profiles}\label{sec:4.5}

\textbf{Profile construction and compression.} Across 58 participants, mean pairwise accuracy was 60.53\% for description-derived profiles (D), 60.30\% for image-derived profiles (P), and 61.53\% for rated-image conditioning (I). Neither primary contrast showed a detectable difference: D\ensuremath{-}P was +0.23 percentage points [\ensuremath{-}1.96, +2.37], and P\ensuremath{-}I was \ensuremath{-}1.23 points [\ensuremath{-}4.01, +1.56]. No equivalence or noninferiority margin was specified; these intervals do not establish equivalent performance.

\textbf{Participant specificity.} Image-derived profiles exceeded non-personalized prediction by 5.09 points [1.81, 8.35] and wrong-person profiles by 4.96 points [1.12, 8.87]. Description-derived profiles exceeded the corresponding controls by 5.32 points [1.97, 8.51] and 5.83 points [2.23, 9.58], respectively. These contrasts support person-specific predictive information under the tested conditions.

\textbf{Supporting comparisons and coverage.} Explicit domain organization did not detectably improve on P (C\ensuremath{-}P +0.27 points [\ensuremath{-}2.10, +2.66]). The matched numerical direction and ridge references achieved 62.52\% and 61.83\%, respectively; all four P/D-versus-numerical intervals spanned zero. All 903 descriptions, 174 profiles and 8,120 model judgments were valid. Every contrast retained 58 participants, and complete-valid-person sensitivity estimates were identical to the primary-scoring estimates. Appendix \ref{sec:C.8} provides all conditions and contrasts, including coverage and human-tie exclusions.

\section{Discussion}\label{sec:5}

A taste profile is learned from a person's judgments, but those judgments do not determine it alone. Our analyses show how the population reference and the organization of evidence enter the account a model gives of the person. Personal histories improve prediction, yet the repeatability of a fitted profile depends on how those histories are represented and compared. This makes the construction of the profile consequential for both evaluation and design: before treating a score as a fact about someone's taste, we need to understand what the system measured.

\subsection{What a fitted profile reflects}\label{sec:5.1}

The person is in the profile. Individual histories improve pairwise prediction over a task-specific reference in both collections, and on PAMELA the gain survives a control that keeps the pipeline and the training images but replaces the person's ratings with the crowd's ratings of those same images (§\ref{sec:4.1}). The written-profile evaluation makes the same point in a different representation: a profile written from the correct person's ratings predicts their held-out choices about five percentage points better than a profile written from someone else's (§\ref{sec:4.5}). What is retained is therefore neither only image quality that anyone would recognize nor only fluent prose that could describe anyone. It is information carried by this person's record of judgments, the assumption behind grounding simulated individuals in their own self-reports rather than in a persona \cite{park2026agents}, and consistent with the discrepancies that appear when persona-based simulations stand in for real audiences' design preferences \cite{kuric2026distorted}. TASTE's authors describe a weak shared order among designers and substantial rater-specific variation \cite{zhu2026taste}; part of that variation is predictively useful, since a designer's own history outperforms the aggregate learned from their cohort. The benefit is also uneven, as Goree et al. observed for few-shot personalization \cite{goree2023correct}: a positive mean gain still leaves seven of 152 people without a positive gain on PAMELA and 14 of 45 designer–criterion units without one on TASTE.

The crowd is in the profile too, and not as its rival. The primary PAMELA predictor combines a personal score with crowd ratings, while TASTE's reference is learned from other designers in the cohort. On PAMELA, the diagnostic associated with benefit measures repeatability relative to the crowd: its association is \ensuremath{\rho} = .49, compared with .12 for the own-rating diagnostic, whose interval spans zero (Appendix \ref{sec:C.2}). Agreement with others and consistency with oneself are different properties, as Chen et al. emphasize \cite{chen2022typicality}; Disagreement Deconvolution similarly separates stable differences of opinion from response noise \cite{gordon2021disagreement}. Our diagnostic concerns fitted directions rather than repeated human responses, but it makes the reference consequential in a related way. It asks whether the model repeatedly recovers a person's departures from that reference; greater repeatability is associated with greater predictive benefit. This does not isolate the source of all benefit. It does show why the reference must be specified when interpreting the score: thinning PAMELA's crowd information weakens the pilot association (Appendix \ref{sec:C.7}). Jury Learning makes the population a classifier emulates an explicit design choice \cite{gordon2022jury}. Evaluating a personal model likewise requires asking whose judgments define the population against which the person is represented.

The organization of the evidence is in the profile as well. Regrouping the same 240 training images and ratings into visually similar sets of four lowers split-half agreement by .30 and fixed-test accuracy by 1.35 percentage points, with no change in what any participant judged (§\ref{sec:4.3}). A plausible explanation is that nearby images supply fine contrasts while withholding broader differences useful for ranking; the experiment does not isolate that mechanism. Its more direct implication is that a fixed record of judgments can yield differently repeatable and differently useful profiles. Choice-design research studies how comparison composition changes the information in an answer \cite{huber1996utility}, and active reward learning distinguishes uncertainty about preferences from uncertainty about responses \cite{biyik2020questions}. Our analysis locates a further dependence in the use of those answers: the comparisons formed from recorded judgments affect what the estimator recovers. This extends the measurement concern raised by feature-dependent coherence estimates \cite{said2018coherence} to the organization of training comparisons. Preference-construction research examines how contexts shape judgments \cite{bettman2008construction}; here, even after judgments have been recorded, constructing the evidence shapes their representation.

\subsection{Reliability as a measurement rather than a verdict}\label{sec:5.2}

The distinction between the person and the fitted profile changes how reliability should be read. Recommender research has related variation in people's ratings to limits on prediction \cite{said2012noise,bellogin2014barrier}. Here, however, the measured quantity is agreement between representations fitted to different samples of recorded judgments. Its positive retrospective association with benefit persists across the tested encoders and estimators, although it is weaker for collaborative filtering (§\ref{sec:4.4}). The regrouping result shows why that association does not make the score an intrinsic property of the person: the same judgments produce different repeatability under different comparison constructions. Following Jacobs and Wallach's distinction between a construct and its operationalization \cite{jacobs2021measurement}, we interpret the score as evidence about a profile learned through a particular procedure. Its usefulness must be assessed against the prediction task and reference for which that profile is intended.

An association across people also leaves open a practical question: can a short history tell a system who will benefit? The retrospective association is .49, while the 40-rating pilot yields .24; these designs differ in participants and evaluation as well as diagnostic depth. In the pilot, the tested score-only model has negative out-of-person R\ensuremath{^{2}}, and people in the lowest-scoring group often still benefit (§\ref{sec:4.2}). The follow-up depth analysis helps explain why an individual decision is difficult. With final predictor training fixed, evaluating benefit on all unused images raises the 40-rating diagnostic's association to .34; using 200 ratings for the diagnostic raises it to about .55 (Appendix \ref{sec:C.2}). Both the diagnostic and the outcome used to judge it are estimated from limited evidence. XPASS-Vis likewise found that its measured user attributes did not systematically predict gains from domain adaptation \cite{hayashi2026xpass}, although our diagnostic and prediction task differ. Neither finding establishes a rule for deciding who should receive personalization. Nor do these replays identify a universal rating budget: PAMELA's few-shot rating-prediction results \cite{maerten2026pamela} concern different predictors and outcomes from the ranking tasks studied here.

\subsection{Implications for systems that learn taste from a short history}\label{sec:5.3}

These findings make profile construction part of the design of a personal system. They support two implications for evaluating numerical profiles and motivate a third for making profiles inspectable.

\textbf{Examine the comparisons before asking for more judgments.} A low repeatability score should prompt inspection of how the available evidence was used. In our regrouping analysis, changing the comparisons changes the score and prediction without adding a single rating. A system designer can therefore evaluate alternative organizations of an existing history before assuming that more feedback is necessary. Extending that choice to the elicitation interface requires a study of how people judge the proposed sets (§\ref{sec:5.5}). In either case, holding the test task fixed is essential to distinguishing a change in what the model learns from a change in how difficult it is to evaluate.

\textbf{Validate decisions about personalization on benefit.} The tested short-history diagnostic does not provide a validated basis for withholding personalization: low-scoring participants often still benefit. Using it to request more feedback or display confidence would likewise require evaluating the consequences of that decision. The historical score-guided allocation policy did not detectably improve on uniform allocation, and the separate coverage-based selection policy did not detectably improve on random selection at the tested budget (Appendix \ref{sec:C.5}). These findings leave open policies that seek informative distinctions or account for the effort of answering \cite{koyama2017linesearch}. They make the evaluation target explicit: a policy should improve the benefit or interaction it is intended to support, rather than merely increase the repeatability score.

\textbf{Make the profile's evidence and reference inspectable.} Scrutable user models \cite{kay2013scrutiny,balog2019scrutable} and natural-language profiles \cite{radlinski2022profiles,ramos2024profiles} give people ways to inspect and correct a system's account of them. Our findings motivate making the basis of that account visible. For example, a proposed interface could distinguish a preference inferred from a designer's own judgments from one supplied by a population reference, and show which examples support each inference. This is a design proposal, not an explanation method validated by our experiments. The written profiles retain person-specific predictive information (§\ref{sec:4.5}), but their intervals establish neither an accuracy advantage nor equivalence to rated-image conditioning or the matched numerical references. Their ability to support understanding and correction therefore needs its own evaluation, alongside prediction, as recommender user-experience research emphasizes \cite{knijnenburg2012experience}.

\subsection{Limitations of the evidence}\label{sec:5.4}

The strongest claims are bound to their information regime. PAMELA's crowd reference uses other people's ratings of the very images being predicted, and the pipeline centers and standardizes features over the available catalog (Appendix \ref{sec:B.1}, \ref{sec:B.3}). The 5.2-point gain, the crowd-relative diagnostic and its .49 association therefore describe prediction within an existing crowd-rated catalog. A system that must score images no one has rated faces a different problem, and the own-rating diagnostic, which is the one available in that setting, was not detectably associated with benefit here. TASTE's reference is learned from training briefs and is closer to that setting, which is one reason its numbers should not be ranked against PAMELA's. Encoder and estimator checks show that the pattern is not an artifact of one feature space, but the size of the benefit and the usefulness of the pilot score change with the estimator (Appendix \ref{sec:C.7}).

The people are not a random sample of anyone. PAMELA's depth thresholds select participants with unusually many ratings, and the matched-budget comparison broadens coverage to shallower raters without removing that selection. TASTE contributes ten designers in two disjoint cohorts who judged shared images, so its 45 designer–criterion units are not 45 people, its intervals are conditional on the observed stimuli, and its aesthetic-versus-fidelity contrast is not a within-person comparison. The project began by asking which design criteria should be personalized; with disjoint cohorts and low power at the criterion level, the present data do not settle that question (§\ref{sec:3.6}).

All of the evidence is retrospective. The pilot is an offline replay of a recorded history rather than onboarding, and TASTE's reliability diagnostic overlaps the records used to evaluate prediction. The regrouping experiment reorganizes ratings that were collected under the original interface: it establishes what the estimator recovers from differently organized evidence, not how people would judge the new sets, and the mechanism suggested in §\ref{sec:5.1} is an interpretation the design does not isolate. We also did not measure any person's own test–retest consistency. Repeated judgments would supply evidence about response variation that resampling a fixed record cannot provide; the present analyses cannot partition instability into contributions from the person and the measurement procedure.

The analysis set grew as the questions changed. The subgroup, model-extension and allocation analyses are exploratory, and their null results apply to the tested conditions. Scoring conventions differ across analyses, with a half-credit sensitivity check leaving the rounded main gain unchanged (Appendix \ref{sec:B.3}). The written-profile evaluation is narrower still: one model configuration run once, two image domains, one split and 20 candidate pairs per person, with intervals that resample people but not images or donor assignments, and no adjustment for the number of contrasts. Its 58 participants were held out from development but come from the same corpus as the numerical analyses, and a profile that validates and cites its evidence is not thereby a faithful account of the person's reasons.

Finally, every outcome here is agreement with a recorded judgment. Effort, trust, agency, preference change and whether anyone wants a personalized interface were not measured, and no profile was shown to its owner. These are less gaps in the analysis than the boundary of what secondary analysis can establish, and they define the studies that follow.

\subsection{Toward visual preference twins}\label{sec:5.5}

An interactive visual preference twin is a longer-term goal: it would maintain a representation through interaction with its owner, in keeping with accounts of digital twins that emphasize synchronization and feedback \cite{lauer2024twin}. The profiles studied here supply a starting point: they retain information that predicts some of their owners' judgments. Moving from that evidence to a useful twin requires studying how the representation changes when people judge again, encounter a new context, or correct what the system has inferred. The measurement account makes these next questions concrete.

\textbf{Measure the person's own repeatability.} Park et al. evaluate an agent's predictions in relation to the person's response consistency over time \cite{park2026agents}. Repeated judgments of the same images would let a visual-preference study examine that relationship alongside the repeatability of fitted profiles. Agreement between judgments and agreement between feature directions describe different objects, so their difference is not a measure of error attributable to the model. Instead, repeated responses would allow a study to examine how variation in judgments and choices in fitting each contribute to the predictions a person receives.

\textbf{Design elicitation for measurability, with people in the loop.} Regrouping shows that comparison composition is a lever over the recovered profile. Choice design optimizes comparisons for information about the person \cite{huber1996utility,biyik2020questions}; a twin would also want comparisons under which the profile is repeatable and remains informative across the contexts it will serve. The missing experiment is the one regrouping cannot supply: people judging sets constructed under competing grouping policies, with the test task held fixed and judgment effort measured alongside accuracy, as elicitation studies have done for other feedback designs \cite{pommeranz2012elicitation,chang2015groups}.

\textbf{Evaluate written profiles by what correction does.} Simulated edits to a natural-language profile can change recommendations \cite{ramos2024profiles}; an owner's correction should be evaluated against what that owner subsequently judges. The held-out prediction task provides one outcome, while a comparison with wrong-person profiles could test whether owners recognize an account specific to themselves. These evaluations would distinguish a readable profile from one that supports useful control. Before asking people to edit, perturbing the cited evidence could also test whether the profile's predictions depend on the examples offered in support of its claims. None of these properties follows from fluent wording or valid evidence identifiers alone.

\textbf{Treat the reference as a design decision.} If the profile encodes departure from a reference, the reference can be chosen. A designer might be represented relative to their studio, a client's audience, or a brief's intended viewers rather than a general crowd; TASTE's cohort-specific references are a small instance. Jury Learning made the composition of the emulated population an explicit and inspectable choice \cite{gordon2022jury}. Making the reference behind a personal profile equally explicit would let a person see not only what the system believes they like but whom it is comparing them to.

These studies would make the owner a participant in the representation's development. They also need to address time and context. Preferences and rating behavior can change \cite{koren2009temporal}, while our replays treat a history as exchangeable and cannot distinguish drift from response variation. PAMELA's corrected cross-domain direction agreement of about .35 (Appendix \ref{sec:C.4}) concerns similarity between fitted directions; it does not establish how well a profile learned in one domain predicts judgments in another. A twin would need to be evaluated as it moves across these conditions and as its owner intervenes. Its value ultimately lies in the interaction it supports: whether people find it useful, understandable and worth correcting \cite{knijnenburg2012experience}.

\section{Ethics and Data Statement}\label{sec:6}

\textbf{Data and participants.} This paper reports secondary analyses of two publicly released datasets, TASTE \cite{zhu2026taste} and PAMELA \cite{maerten2026pamela}, under their MIT and CC BY 4.0 licenses. We recruited no participants and had no contact with the people whose judgments they record. Both releases identify participants only by dataset-local codes, both report informed consent at collection, and we made no attempt at re-identification. PAMELA's demographic fields enter only the aggregate peer-reference controls of Appendix~\ref{sec:B.2}.

\textbf{Ethics review.} Because the work involves neither interaction with participants nor identifiable private information, it falls outside the definition of human-subjects research in the US Common Rule (45 CFR 46.102(e)), and no institutional review was sought.

\textbf{External processing.} The natural-language extension sent resized PAMELA images and their ratings to a commercial vision-language model API with response storage disabled; under the provider's default terms, such data are not used for training, and abuse-monitoring logs are generally retained for up to 30 days, subject to the provider's legal and safety exceptions. We do not redistribute the underlying image datasets beyond the examples reproduced in this paper. The generated profiles are model inferences rather than participants' own words, and participant-level outputs remain private (Appendix~\ref{sec:A}).

\textbf{Use of AI tools.} AI tools assisted with coding, analysis design and writing. Every empirical claim rests on recorded code and outputs, for which the authors take responsibility.

\section{Conclusion}\label{sec:7}

We asked what a visual preference model retains about the person whose judgments it learns from. On PAMELA, personal histories improve pairwise prediction over the crowd reference by 5.2 percentage points, and the exploratory written-profile evaluation finds information specific to the person whose history supplied the profile. Yet what the system recovers depends on its construction: the reliability association depends on the population-reference procedure, and regrouping identical judgments changes both profile repeatability and prediction on an unchanged test. TASTE provides complementary evidence from professional design: personal histories improve prediction over the other-designers' reference by 2.3 percentage points, under a different task and information setting.

The contribution is an account of personal representation in which the person's judgments, the reference, and the organization of evidence must be considered together. A repeatability score is informative within that account, but it cannot stand in for the benefit of personalization. The tested short-history diagnostic does not establish useful prediction of individual benefit, and low-scoring participants often still gain. Evaluating a taste profile therefore requires asking both what it predicts and how the evidence used to construct it shapes that prediction.

A visual preference twin would carry this representation into an ongoing relationship with its owner. The next step is to establish whether people can understand, correct and use the account a system gives of their preferences. The present findings provide an empirical basis for that work while keeping the person distinct from the profile through which the system represents them.

\section*{Image credits}
Dataset image examples are reproduced from PAMELA by Maerten et al.~\cite{maerten2026pamela}, released under \href{https://creativecommons.org/licenses/by/4.0/}{CC BY 4.0}, and TASTE by Zhu et al.~\cite{zhu2026taste}, released under the MIT License (copyright \copyright\ 2026 Lica). Sources: \url{https://huggingface.co/datasets/bethgelab/PAMELA} and \url{https://huggingface.co/datasets/purvanshi/TASTE}. Images are scaled and arranged with annotations and schematic elements added by this paper's authors. Original dataset-image licenses continue to apply; the TASTE permission notice accompanies the source archive. The worked example uses schematic training judgments and an outcome-selected held-out success pair, as disclosed in its caption.

\bibliographystyle{ACM-Reference-Format}
\bibliography{references}

\appendix

\newcommand{\appendixcounters}[1]{\setcounter{figure}{0}\setcounter{table}{0}\renewcommand{\thefigure}{#1\arabic{figure}}\renewcommand{\thetable}{#1\arabic{table}}\renewcommand{\theHfigure}{#1.\arabic{figure}}\renewcommand{\theHtable}{#1.\arabic{table}}}

\clearpage
\appendixcounters{A}

\section{Availability of Materials}\label{sec:A}

A public analysis artifact does not yet accompany this preprint. We are preparing a separate release of analysis code, configuration files and prompts, split/seed/donor manifests, and summary outputs supporting the estimates in the main text and Appendix~\ref{sec:C}, subject to permission and privacy review. The planned README will map reported analyses to their implementation and output files and record the resampling procedures and replicate counts (Appendix~\ref{sec:B.3}).

The materials will separate the corrected analyses reported here from the historical exploratory runs described in Appendices~\ref{sec:B.7} and~\ref{sec:C.5}, which used earlier predictors and score definitions. The historical runs are retained for completeness; they are not additional studies. TASTE and PAMELA are distributed by their authors \cite{zhu2026taste,maerten2026pamela}; the planned analysis materials will not redistribute the dataset image collections. Raw participant-level outputs of the natural-language extension (generated descriptions, profiles and pairwise judgments) are retained privately rather than redistributed (§\ref{sec:6}); the planned materials include prompts, validation code and aggregate results. Exact reproduction from a fresh model run is not assured because the recorded model alias is not an immutable snapshot (Appendix~\ref{sec:B.8}). Recomputing participant-bootstrap intervals from saved scores requires access to the corresponding participant-level summaries; aggregate means alone do not suffice.

\appendixcounters{B}

\section{Detailed Methods}\label{sec:B}

\begin{figure}[htbp]
\centering
\includegraphics[width=\linewidth,height=.75\textheight,keepaspectratio]{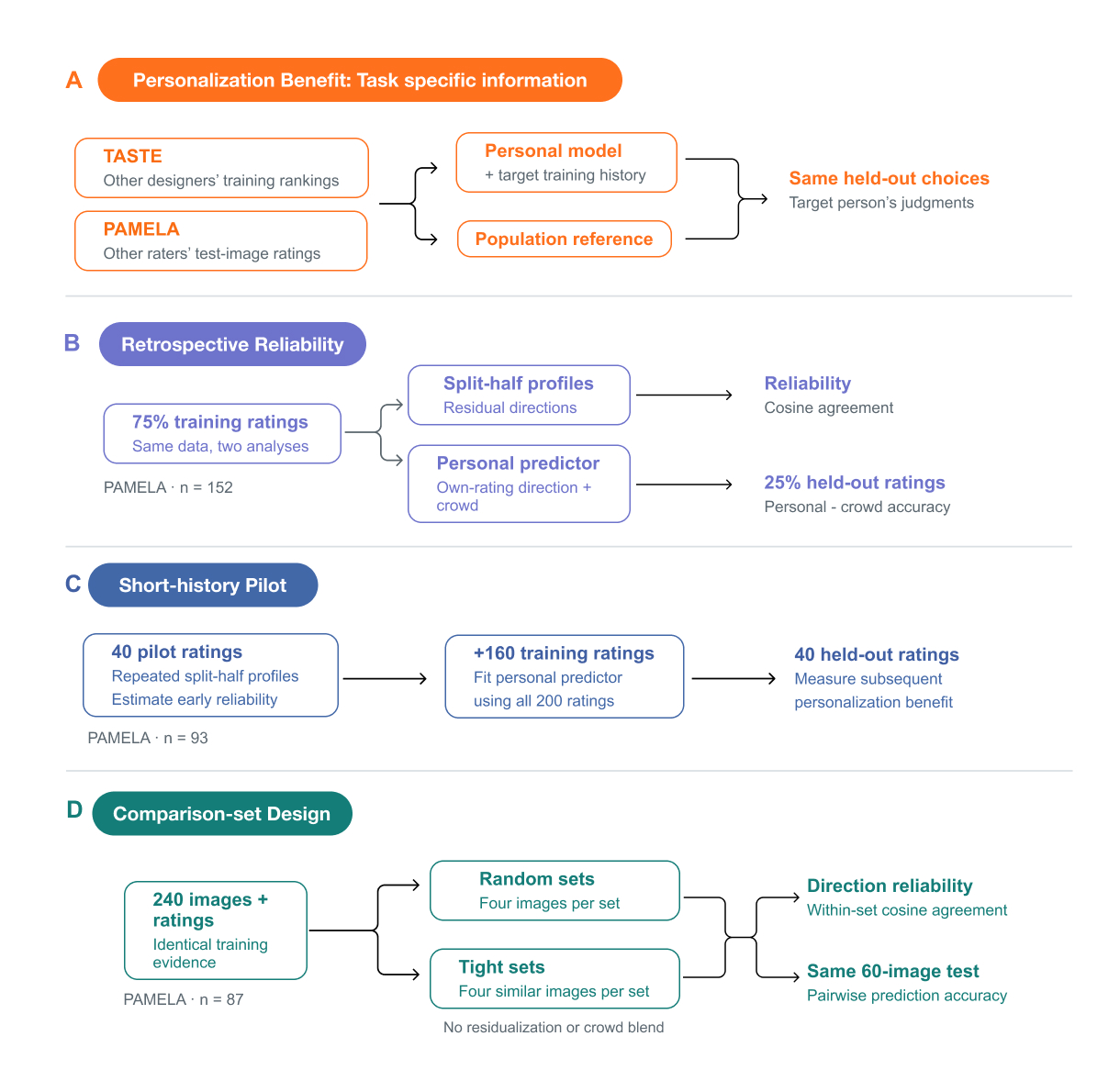}
\caption{Information available to models and evaluation designs across the numerical analyses. (A) TASTE’s population reference uses other designers’ training rankings, excluding held-out-brief judgments; PAMELA’s reference uses other raters’ ratings of the evaluation images. (B) The same training portion supports residual-direction reliability estimation and fitting of the personal predictor; reliability is related to held-out personalization benefit. (C) Reliability estimated from 40 pilot ratings is related to benefit after fitting with all 200 training ratings. (D) Identical training images and ratings are regrouped, and both conditions are evaluated on the same held-out images. The analyses differ in participants, estimators, splits, and aggregation. Supporting TASTE reliability evidence is retrospective with record overlap. No new human responses were collected.}
\label{fig:B1}
\Description{Four lettered rows. A: personalization benefit; TASTE's reference comes from other designers' training rankings and PAMELA's from other raters' test-image ratings, and a personal model with the target's training history is scored against a population reference on the same held-out choices. B: retrospective reliability on PAMELA with 152 people; the 75 percent training ratings feed both split-half residual-direction profiles, scored by cosine agreement, and the personal predictor, scored on the 25 percent held-out ratings as personal minus crowd accuracy. C: short-history pilot on PAMELA with 93 people; 40 pilot ratings give an early reliability estimate, 160 further ratings complete the predictor fitted on all 200, and 40 held-out ratings measure benefit. D: comparison-set design on PAMELA with 87 people; the same 240 images and ratings are arranged into random or tight sets of four and compared on within-set cosine agreement and on the same 60-image test, with no residualization or crowd blend.}
\end{figure}

This appendix specifies the feature processing, estimators, tuning grids, split rules and secondary-analysis designs that the main text summarizes. Table~\ref{tab:B1} expands the study overview in Table~\ref{tab:1}, and Figure~\ref{fig:B1} draws the information available to each predictor in the three numerical analyses. Appendix~\ref{sec:A} describes the materials to be released.

\begin{table}[htbp]
\centering\footnotesize\setlength{\tabcolsep}{4pt}
\caption{Study designs and information available to the predictors. Each row uses recorded human judgments. “Hidden” means withheld target-person judgments; the PAMELA population reference may still use other people's ratings of those images.}\label{tab:B1}
\begin{tabular}{>{\raggedright\arraybackslash}p{0.207\linewidth}>{\raggedright\arraybackslash}p{0.189\linewidth}>{\raggedright\arraybackslash}p{0.252\linewidth}>{\raggedright\arraybackslash}p{0.252\linewidth}}
\toprule
Analysis & People / unit & Training and evaluation & Predictor and reference \\
\midrule
TASTE personal prediction & 10 designers; 45 designer–criterion units & 75/25 split of shared-asset-linked brief groups; five seeds & Personal within-brief direction versus direction learned from the other four designers' training rankings \\
PAMELA retrospective prediction and reliability & 152 people, \ensuremath{\geq}120 ratings & 75/25 image split; reliability uses training halves; three main seeds & Own-rating direction blended with crowd scores versus crowd scores alone \\
PAMELA pilot & 93 people, \ensuremath{\geq}240 ratings & 40 pilot + 160 further training + 40 hidden ratings; five streams & Pilot reliability related to benefit after 200 training ratings \\
Measurement-depth analysis & 93 people; 87 eligible for the 120-item test & Final training remains 200; diagnostic and test sizes vary & Same final predictor; different amounts of evidence used to measure reliability and benefit \\
Fixed-test grouping & 87 people, \ensuremath{\geq}300 rated images & Same 240 training / 60 hidden images within each of three splits & Rating-weighted within-set directions; no crowd blend in the main grouping contrast \\
Encoder / estimator checks & Main 152-person and 93-person designs & Matched people and splits & Alternative image features or personal score component; same crowd-reference regime \\
Matched shallow-history check & 34 shallow and 152 deeper raters & 40 training / 20 hidden ratings & Same personal blend and crowd reference at a common budget \\
Natural-language profiles & 58 people, \ensuremath{\geq}40 usable ratings in each of two domains; extension development/preflight excluded & 40 training / 40 hidden images; 20 disjoint pairs; one frozen split & Shared vision-language model with rated images or written profiles; non-personalized/wrong-person controls and training-only V/R references \\
\bottomrule
\end{tabular}
\end{table}

\subsection{Visual representation}\label{sec:B.1}

All primary analyses use frozen Qwen3-VL-Embedding-2B features. Each image is represented by a global component and a $3\times3$ spatial-grid component; each component is unit-normalized, the two are concatenated into a 20,480-dimensional vector, and the result is normalized again. The encoder is never fine-tuned, and later analyses read cached features.

Preprocessing then follows the task. TASTE centers candidate vectors within each four-image brief and renormalizes them. The primary PAMELA pipeline centers image vectors over the available catalog and renormalizes them. The grouping analysis additionally centers and normalizes candidates within each constructed set. These operations use image features only, never target ratings. Catalog-level centering and scoring-set standardization (Appendix~\ref{sec:B.3}) nonetheless make the catalog part of the method, so the PAMELA evaluation should not be read as a strictly inductive test on an unseen catalog.

\subsection{Numerical taste profiles, personal predictors, and population references}\label{sec:B.2}

\textbf{TASTE: learning from rankings within a brief.} Let $x_{i,S}$ denote the normalized, within-brief-centered representation of candidate $i$ in brief $S$. The two higher-ranked images are contrasted with the two lower-ranked images, and the contrasts are summed over the training briefs $\mathcal{T}$:

\begin{equation}c_{u,S}=x_{(1),S}+x_{(2),S}-x_{(3),S}-x_{(4),S}, \qquad d_u=\operatorname{unit}\!\left(\sum_{S\in\mathcal{T}}c_{u,S}\right).\end{equation}

A candidate in a held-out brief is scored by $d_u^\top x_{i,S}$. The aggregate reference applies the same construction to the ordering induced by the other four designers' mean ranks on the training briefs, within the same cohort and criterion; it never sees their judgments of the held-out briefs. Briefs that share image assets stay together in the 75/25 train/test split. Results are averaged within designer–criterion unit over five seeds (0–4).

\textbf{PAMELA: learning from absolute ratings.} Let $x_i$ be the catalog-centered, normalized vector of image $i$. For a permitted training set $I$, the personal direction is

\begin{equation}d_u(I)=\operatorname{unit}\!\left(\sum_{i\in I} [r_{u,i}-\bar r_u(I)]x_i\right).\end{equation}

The population reference $m_{-u}(i)$ is the mean rating of image $i$ from all raters other than the target $u$; if none remain, the implementation falls back to the global mean over permitted raters. Unlike TASTE's learned aggregate, this reference uses other people's ratings of the evaluation images themselves. The PAMELA comparison is therefore crowd-assisted prediction within an existing catalog, not prediction for new images without crowd evidence.

\textbf{Controls.} The generic-quality control replaces the target's training ratings with crowd ratings of the same training images and leaves the feature pipeline and blend unchanged. It tests whether the target's own labels add value beyond that control; it does not partition the gain into ``pure taste'' and generic quality. Peer controls substitute another person's residual direction, or the average direction of demographically matched peers. Matching uses age bin, gender and nationality, relaxing to age bin and gender when fewer than three peers are eligible; a random group of the same size controls for group size. Donor residual references exclude both target and donor.

\subsection{Blending, evaluation, and uncertainty}\label{sec:B.3}

\textbf{Blend.} The personal projection and the crowd score are standardized separately over the set $J$ being scored:

\begin{equation}Z_J(v_i)=\frac{v_i-\operatorname{mean}_{j\in J}v_j} {\operatorname{sd}_{j\in J}v_j+10^{-9}},\qquad s_u(i)=Z_J(m_{-u}(i))+w\,Z_J(d_u^\top x_i).\end{equation}

Two-fold validation within the outer training set selects $w$ from $\{0,.25,.5,.75,1,1.5,2,3,4,6,8\}$ by mean validation pairwise accuracy; the direction is then refitted on the full outer training set. Standardization over validation or hidden candidates uses their scores, never their target ratings. TASTE's primary personal-versus-aggregate contrast and the fixed-test grouping contrast do not use this blend.

\textbf{Outcome.} We score all six within-brief pairs on TASTE and all unordered pairs with unequal human ratings in PAMELA's main hidden set. Accuracy is computed within person or designer–criterion unit before aggregation. Benefit is the paired difference between the personal predictor and the specified population reference; a difference of .01 is one percentage point.

\textbf{Ties.} The recorded TASTE scorer and the primary PAMELA retrospective ladder use strict order comparisons, so exact model ties do not uniformly receive half credit; a saved half-credit sensitivity check moves PAMELA's mean benefit from .051572 to .051570 and leaves the rounded result unchanged. The pilot and fixed-test grouping analyses give model ties half credit and exclude human ties. Scoring conventions therefore differ across analyses, and each reported estimate follows the convention of its recorded analysis.

\textbf{Uncertainty.} All intervals are 95\% percentile bootstrap intervals. PAMELA intervals resample people and keep each person's seeds or streams together. TASTE intervals clustered by designer keep each designer's criteria together; ordinary unit-level intervals are reported where relevant. Designer clustering does not resample the briefs that designers share, so inference remains conditional on the observed stimuli. The main PAMELA benefit interval and the fixed-test grouping intervals use 5,000 person-bootstrap replicates; the retrospective and pilot associations use 2,000; the TASTE association uses 5,000 designer-cluster replicates, keeping every criterion row of a sampled designer; the natural-language contrasts use 10,000 (Appendix~\ref{sec:B.8}). Resampling always operates on person- or unit-level summaries, never on image pairs or replay streams as if they were independent participants. Per-criterion and other subgroup analyses are exploratory.

\textbf{Target-label isolation.} In the main PAMELA analysis, each person's ratings are split 75/25 under seeds 0–2. Any centering or tuning that depends on target labels uses training data only, and target ratings are excluded from crowd and donor references. Perturbing hidden target labels left every audited fitted quantity unchanged for all 152 people. This check supports the stated isolation rule; it does not rule out every conceivable dependency.

\subsection{Direction reliability: retrospective measurement versus a pilot}\label{sec:B.4}

\textbf{Diagnostic.} On PAMELA, reliability is the agreement between directions fitted to crowd-residualized training ratings. For each half $I$, we subtract the target-excluded crowd reference and center the residuals within that half:

\begin{equation}z_{u,i}^{I}=(r_{u,i}-m_{-u}(i)) -\operatorname{mean}_{j\in I}(r_{u,j}-m_{-u}(j)),\qquad d_u^{\mathrm{res}}(I)=\operatorname{unit}\!\left(\sum_{i\in I}z_{u,i}^{I}x_i\right).\end{equation}

Reliability is the cosine between the two fitted directions. This residualized diagnostic differs from the own-rating direction used by the personal predictor; the own-ratings-only diagnostic omits the crowd subtraction.

\textbf{Retrospective analysis.} Each seed's score uses two halves of the outer 75\% training portion. Scores and benefits are averaged per person over seeds 0–2 before their Spearman association is computed. ``Full record'' in the archived outputs denotes this variable-depth training analysis, not access to the hidden test. Seeds 3–5 provide a separate split-half confirmation, and the between-person reference compares independently sampled halves from different people.

\textbf{Pilot replay.} Each of 93 people contributes a disjoint 40-rating pilot, 160 further training ratings and 40 hidden ratings. The pilot score averages 50 random split-half cosines within the 40 pilot ratings; benefit is evaluated after fitting on all 200 training ratings. Five replay streams (101–105) vary the partition. The score–benefit correlation is computed across people within each stream, and the five correlations are averaged; bootstrap resampling keeps a person's streams together.

\textbf{Out-of-person prediction.} Prediction of benefit for held-out people uses ordinary least squares with an intercept and five folds over participants (fold seed 0), with all five streams of a person in the same fold and predictors standardized on the training fold only. The score-only model uses the crowd-relative pilot diagnostic; supporting models use crowd disagreement and rating spread, with or without that diagnostic. Out-of-fold $R^2$ is one minus the pooled squared prediction error divided by the sum of squared deviations from the overall outcome mean across the 465 person–stream records. That denominator is a descriptive reference, not the error of a mean predictor fitted within each training fold.

\textbf{Measurement depth.} Final training stays fixed at 200 ratings while the diagnostic subset (20, 40, 80, 120 or 200 ratings) and the hidden evaluation set (40, 80, 120 or all unused ratings) vary. The 120-item test has 87 eligible people; the other test conditions have 93. Because streams vary training as well as evaluation samples, agreement of benefit across streams reflects both, not test length alone.

\textbf{TASTE association.} The saved personal-versus-aggregate benefits are joined to split-half scores computed from all 80 briefs per designer–criterion unit (40/40 halves). These scores are retrospective: the diagnostic record can overlap the briefs used to evaluate the separately fitted predictors, so the association is neither a training-only pilot nor an independent validation of prospective prediction.

\subsection{Fixed-test comparison grouping}\label{sec:B.5}

For each of 87 PAMELA participants, we select 300 rated images and split them into 240 training and 60 evaluation images. Both sets stay identical across grouping conditions within each of three splits (seeds 21–23), which isolates training grouping from test difficulty.

The 240 training images are partitioned into 60 sets of four, either at random or by near neighbors in a normalized 512-dimensional random projection of the image features. Tight grouping draws unused companions from a small nearest-neighbor window and falls back to the closest available candidates when the window is exhausted. The tightest condition uses a window of 1\% of the training images, with at least three neighbors available for selection. The same images and their original five-point ratings enter both conditions.

Unlike TASTE's estimator, this one retains rating magnitudes. Within each set it centers and normalizes the candidate vectors, weights them by the ratings centered within that set, and sums the weighted vectors across sets; the aggregate direction is normalized. Reliability is the cosine between directions fitted to two halves of the sets, with no crowd residualization. Prediction uses the direction alone on the held-out images, without the PAMELA crowd blend.

The primary accuracy contrast scores all unequal-rated pairs among the same 60 evaluation images, averages split-specific differences within person and bootstraps people. Secondary analyses also regroup the evaluation images to characterize test difficulty, and compare coverage-based with random example selection at 20- and 40-rating pilot budgets. Throughout, the ratings were recorded before regrouping: the manipulation acts on the analysis, not on what participants saw.

\subsection{Encoder, estimator, and crowd-reference checks}\label{sec:B.6}

\textbf{Encoders.} The main PAMELA retrospective and pilot analyses are repeated with CLIP ViT-L/14 and DINOv2-L/14 features, each combining global and $3\times3$ spatial components with component normalization and catalog centering, on the same people and splits as the primary Qwen analysis.

\textbf{Estimators.} Estimator checks replace the personal score component and keep the population reference, standardization and inner-validation blend selection. We test linear-kernel ridge on centered image features (regularization .1, 1, 10), cosine-weighted nearest training images (10, 20, 40 neighbors) and ratings-based user collaborative filtering (10, 30, 100 neighbors); hyperparameters and blend weights are selected jointly inside the training folds. Collaborative filtering uses positive Pearson similarity over at least three shared training items, shrunk by overlap divided by overlap plus 10, with other-person residual references that exclude target and donor. It remains a crowd-assisted comparator.

\textbf{Crowd density and history depth.} Crowd-thinning checks sample at most 1, 2, 3, 5, 8 or 12 other raters per image, under two sampling seeds, and compare the diagnostic association with the all-rater reference. The matched-budget analysis compares 34 shallow-history and 152 deeper-history participants at 40 training and 20 hidden ratings.

\textbf{Pair strata.} Hidden pairs are also stratified by crowd disagreement (the dispersion of an image's ratings) and by crowd margin (the difference between the two images' crowd means). The two stratifications ask different questions, since disagreement among raters is not the same as the crowd being unable to order two images. The margin analysis is descriptive, because a benefit defined relative to crowd accuracy is mechanically related to baseline difficulty.

\subsection{Secondary analyses and their scope}\label{sec:B.7}

\textbf{Cross-domain agreement.} Cross-domain direction agreement is measured for domains with at least 25 ratings per person. Within-domain reliability averages six split-half comparisons and receives a Spearman–Brown correction; the cross-domain cosine is divided by the geometric mean of the two positive corrected reliabilities, with corrected ratios clipped to $[-1.5, 1.5]$ in the recorded implementation. Finite ratios are averaged within person and then across people; of 149 people contributing domain pairs, 148 have a finite corrected mean. The result is an assumption-dependent disattenuated agreement estimate, not a proportion of variance.

\textbf{Domain-specific prediction.} The separate predictive comparison requires at least 40 ratings in the target domain and eight outside it. Within-domain and global directions are fitted without the held-out target-domain items, and a domain/global mixture is tuned by inner validation. This contrast evaluates the ordering of crowd-residual ratings rather than the main raw-rating task, and the global predictor may use more training ratings than the domain-only predictor; it is not an equal-budget test of context-aware models.

\textbf{Historical learning curves and allocation.} Within-corpus learning curves vary the training budget while keeping each corpus's prediction task. The TASTE grid spans 10–60 briefs; PAMELA extends to 320 ratings in a 57-person high-depth subset. These earlier analyses use direction-based predictors that differ from the corrected blend analyses, which limits numerical comparison, and they do not test a scaling law. Allocation replays use a 40-rating pilot, a 40-image hidden set and training budgets from 40 to 200. Five-fold cross-fitting across people trains a score-by-log-budget accuracy surface that allocates an average of 20, 40, 80 or 120 additional ratings; uniform and score-permuted policies serve as controls. The historical score definitions differ from the corrected pilot diagnostic, so the allocation results concern that recorded policy.

\textbf{Multiple directions and borrowing.} Exploratory TASTE models fit two or three directions and select among them without access to test rankings, with the single direction as reference. Synthetic planted-mode calibrations test whether these procedures recover known structure under specified generators; they say nothing about the prevalence of multiple tastes in people. Cross-criterion borrowing combines a target designer's direction with other criteria and the cohort direction, selecting the mixture inside training and excluding shared test assets.

\subsection{Natural-language profile specification}\label{sec:B.8}

\textbf{Sampling and isolation.} Repeated person–image ratings are averaged. Eligibility requires at least 40 distinct usable images per domain; the manifest records 63 eligible people and 58 evaluation participants after excluding those used in extension development and preflight checks. For each person and domain, 20 images supply training evidence and 20 form ten disjoint hidden pairs. Person and domain splits, history order, pair formation and donor assignment are deterministic under seed 20260909. Selection never depends on hidden rating values, and human-tied pairs are excluded at scoring without replacement. Images may appear in different people's histories. A wrong-person donor must be another evaluation participant whose training images do not overlap the target's hidden images; if none qualifies, the donor condition is reported as unavailable rather than silently substituted.

\textbf{Model and execution.} The frozen configuration requests the model alias gpt-5.6-terra at temperature 0 with reasoning effort none, JSON-object responses, response storage disabled (\texttt{store=False}), the default service tier, SDK retries disabled and a 120-second timeout. Each image is converted to RGB, resized without upscaling to a maximum side of 512 pixels, and encoded as JPEG at quality 85 with image detail set to high. Spot-checked archived outputs record the same returned model identifier; the alias is not an immutable dated snapshot, so exact reproduction depends on provider versioning. Data preparation used NumPy 2.1.3, pandas 2.2.3 and Pillow 11.3.0. The five prompt instructions (description, profile, conditional, plural and judge) are archived and match the recorded implementation. Model weights are not updated.

\textbf{Descriptions and profiles.} Each unique training image is described without its ratings, person identifiers, domain labels or generation prompts. Descriptions contain eight fields (subject and content, palette and light, composition, texture and medium, form and rhythm, typography, aesthetic character, and uncertainty) within a 120-word limit across values; content is retained, so D is not a style-only ablation. P and D receive the same ratings, domain labels and image-local evidence identifiers. Profiles are limited to 300 words including evidence identifiers and contain a summary, preferences, conditional rules and uncertainty. The shared instruction permits distinct coexisting tastes without imposing a fixed number of modes; each claim cites supporting examples and any counterexamples, and low-rated examples may support a dislike. Structural and reference validation checks form and citations, not whether a claim is true of the person. Output-token caps are 650 for descriptions, 1,100 for profiles and 40 for pairwise judgments, which return A, B or tie without an explanation.

\textbf{Controls and numerical references.} C adds an explicit architecture/landscape organization to image-based profile construction. G judges the candidate images without any personal evidence; it is not a measured crowd-rating reference. W and WD substitute the eligible donor's P and D profiles. V and R use the target's training ratings and hidden pairs with the locked Qwen feature components; unlike the main PAMELA blend, they use training-only feature centering and no crowd score. R selects its regularization from $\{0.01, 0.1, 1, 10, 100\}$ by five-fold training-only rating error, with fold centering and intercepts computed on each inner training subset.

\textbf{Failure handling and analysis.} Each description, profile or judgment is allowed one format repair; profile repair identifies the invalid fields without moving citations automatically. A persistently invalid profile invalidates every dependent prediction, including donor uses, and an invalid training description invalidates the dependent D and WD predictions; such predictions receive zero credit. Model ties receive half credit. Missing API work is not scored as a model error: a person's score in an arm requires every planned pair output to be present, with at least one scored pair in each domain. Contrasts use the same contributing people in both arms.

Person-level paired differences use 10,000 bootstrap resamples under the fixed seed. Besides the primary D\ensuremath{-}P and P\ensuremath{-}I contrasts, we report D\ensuremath{-}I, C\ensuremath{-}P, P\ensuremath{-}G, P\ensuremath{-}W, D\ensuremath{-}G, D\ensuremath{-}WD, P\ensuremath{-}V, P\ensuremath{-}R, D\ensuremath{-}V and D\ensuremath{-}R. Intervals are descriptive and unadjusted for multiple comparisons, and no equivalence or noninferiority margin was specified. A complete-valid-person sensitivity analysis retains only people with valid outputs on all 20 pairs in both arms, including human-tied pairs, as a check on the primary zero-credit scoring. Development informed the implementation and its checks, so the extension is not presented as a preregistered confirmatory study. A four-example/profile hybrid tested during development was excluded from this evaluation, and its development accuracy is not a result of this study.

\clearpage
\appendixcounters{C}

\section{Full Numerical Results}\label{sec:C}

Estimates are reported at the precision of the recorded analyses; values given as approximate are approximate in the analysis reports. Accuracy differences are proportions unless translated into percentage points, and all intervals are 95\% bootstrap intervals unless stated otherwise. These are the detailed results behind the main-text account, not additional studies. Replicate counts are given in Appendix~\ref{sec:B.3}, and the source outputs are described in Appendix~\ref{sec:A}.

\subsection{Personalization benefit}\label{sec:C.1}

On PAMELA, the personal blend improves pairwise accuracy over the target-excluded crowd reference by .0516 [.0448, .0587], or 5.2 percentage points, with a positive benefit for 145 of 152 participants. The generic-quality control, fitted to other people's ratings of the same training images, improves by .0060 [.0040, .0082]; the personal predictor exceeds it by .0456 [.0388, .0529]. The target's labels therefore add predictive value beyond this control, although the contrast does not separate the gain into causally distinct amounts of personal taste and generic quality.

On TASTE, the personal direction reaches .5878 accuracy against .5646 for the other designers' learned aggregate, a gain of .0232 [.0090, .0369], or 2.3 percentage points, with 31 of 45 units positive. The designer-clustered interval is [.0086, .0376], conditional on the observed stimuli. Excluding visual hierarchy leaves an exploratory contrast of .018 [.003, .033]; the nine-criterion analysis remains primary.

\subsection{Reliability–benefit associations and pilot prediction}\label{sec:C.2}

\begin{figure}[htbp]
\centering
\includegraphics[width=\linewidth,height=.66\textheight,keepaspectratio]{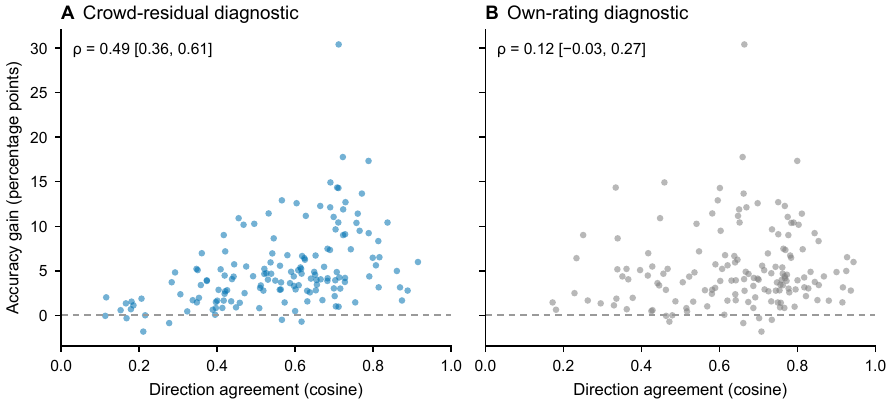}
\caption{PAMELA retrospective associations between direction reliability and personalization benefit (152 people). Each point averages three splits within a person. Crowd-residual reliability (A) has Spearman rho .49 [95\% CI .36, .61]; the own-rating diagnostic (B) is weaker, .12 [\ensuremath{-}.03, .27]. Intervals resample people.}
\label{fig:C1}
\Description{Two scatter plots share accuracy gain on the vertical axis and cosine agreement on the horizontal axis. Crowd-residual reliability shows a positive association, rho .49. Own-rating reliability shows a weaker association, rho .12, with an interval spanning zero.}
\end{figure}

\textbf{Retrospective association.} In PAMELA's variable-depth retrospective analysis, participants with more repeatable residual directions benefit more from personalization (Spearman $\rho$ = .49 [.36, .61]; 152 people). An in-sample score-only regression has $R^2$ = .20; adding crowd accuracy and held-out set size raises the in-sample $R^2$ to .48. These regression statistics describe the fit within this sample and are not estimates of predictive performance for new people. The own-ratings-only diagnostic has a weaker association (.12, interval spanning zero), so the PAMELA result depends on the crowd-residual construction rather than on the repeatability of any preference vector (Figure~\ref{fig:C1}).

\textbf{Pilot.} With a 40-rating pilot, the mean score–benefit association is .24 [.14, .34] across five replay streams (93 people); individual streams range from .07 to .40. The score-only model has an out-of-person $R^2$ of \ensuremath{-}.024 on the 40-item outcome, with the overall outcome mean in the denominator; this statistic does not show that the model fails to outperform a mean predictor fitted within each training fold. People in the lowest score group often still benefit. The score describes variation in observed benefit; it does not supply a rule for withholding personalization.

\begin{figure}[htbp]
\centering
\includegraphics[width=\linewidth,height=.66\textheight,keepaspectratio]{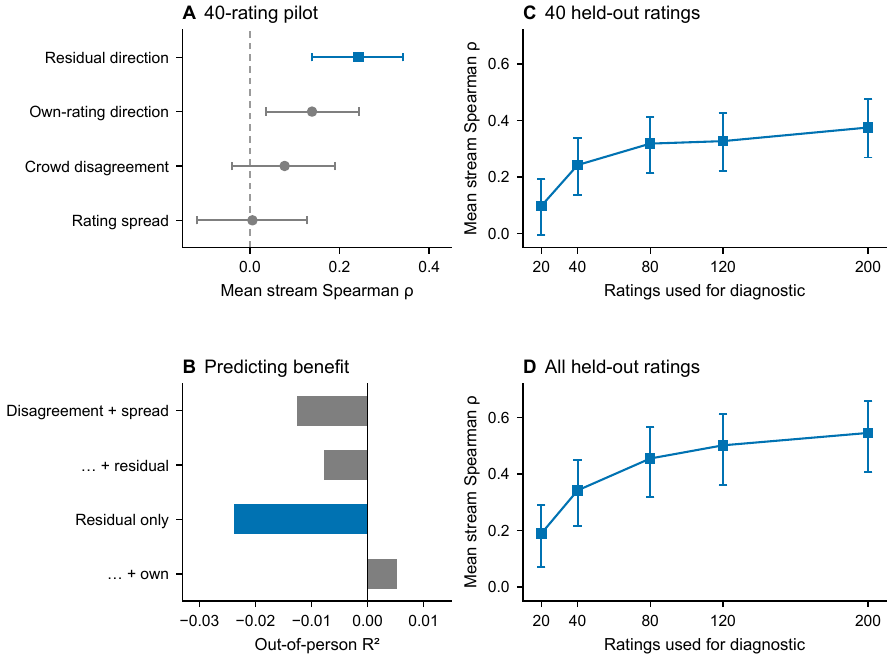}
\caption{Pilot association, individual prediction and measurement depth on PAMELA (93 people, five streams). A: predictor–benefit associations for the 40-rating pilot. B: out-of-person R-squared; rows beginning with an ellipsis add one predictor to the disagreement-plus-spread base. C–D: residual-direction association as diagnostic depth increases, with either 40 (C) or all available (D) held-out ratings (median 344). Final predictor training remains fixed at 200 ratings. Whiskers are archived 95\% person-bootstrap intervals; the depth rerun and original pilot archive use their own interval estimates. Positive association does not establish a useful individual decision rule.}
\label{fig:C2}
\Description{Four panels show pilot correlations, out-of-person prediction performance and diagnostic-depth curves. Residual-direction pilot correlation is .24 while its score-only out-of-person R-squared is \ensuremath{-}.024. Correlation rises to about .55 when all 200 training ratings measure reliability and all available held-out ratings measure benefit. Training volume remains fixed.}
\end{figure}

\textbf{Measurement depth.} Depth matters on both sides of the association. With final training fixed at 200 ratings, evaluating benefit on all unused images raises the 40-rating pilot association to .34 [.21, .45], and using all 200 training ratings for the diagnostic raises it to about .55. Benefit estimates also agree more strongly across replay streams when evaluated on larger hidden sets: .29 at 40 items, .56 at 80 and .70 at 120 in the eligible subset. The 120-item condition includes 87 rather than 93 people, and streams vary training as well as evaluation samples (Figure~\ref{fig:C2}). These results counsel caution about noisy benefit estimates; they do not identify a minimum hidden-set size.

\textbf{TASTE.} TASTE provides supporting retrospective evidence: the 80-brief direction-reliability score is associated with benefit across 45 designer–criterion units at .51 [.27, .72], using a designer-clustered bootstrap. Ten designers and shared stimuli limit generalization, and the diagnostic uses the full brief record rather than an independent pilot.

\subsection{Effects of comparison-set construction}\label{sec:C.3}

Reliability differs across the recorded tasks: mean split-half agreement is approximately .090 for TASTE's within-brief directions and .559 for PAMELA's corrected crowd-residual directions. The shared backbone does not make these the same measurement, since the tasks, rating depths, centering operations and references differ; the gap alone cannot show that one corpus contains less coherent people or that candidate similarity is the cause.

The fixed-test regrouping experiment gives a controlled comparison. For 87 participants, the same 240 training images are reorganized into tight or random sets of four and evaluated on the same 60 hidden images. Tight-minus-random differences are \ensuremath{-}.303 [\ensuremath{-}.330, \ensuremath{-}.275] for split-half direction agreement and \ensuremath{-}.0135 [\ensuremath{-}.0186, \ensuremath{-}.0084] for pairwise accuracy, a decrease of 1.35 percentage points; 24 of 87 participants improve in accuracy. This diagnostic uses within-set rating-weighted directions rather than the crowd-residual score of §\ref{sec:4.2}.

\begin{figure}[htbp]
\centering
\includegraphics[width=\linewidth,height=.66\textheight,keepaspectratio]{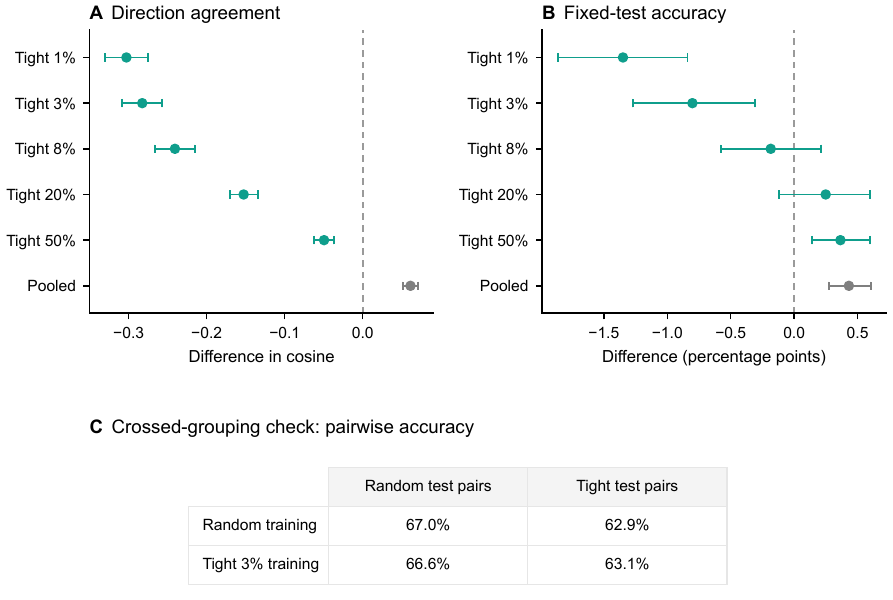}
\caption{Supporting PAMELA regrouping analyses using the same 240 training images and ratings (87 people). A–B: grouping-minus-random effects on direction agreement and fixed-test pairwise accuracy, with 95\% person-bootstrap intervals. Pooled uses all training contrasts rather than sets of four. C: a separate crossed-grouping check with a 3\% training window and random or tight evaluation pairs; this changes evaluated pairs and differs from the primary 1\% fixed-test comparison. No ratings were recollected.}
\label{fig:C3}
\Description{Two forest plots show grouping-minus-random changes on separate cosine and accuracy axes. The tightest 1\% sets reduce agreement by .303 and accuracy by 1.35 percentage points. A lower table shows the separate crossed check: accuracy is approximately 67.0 and 62.9\% for random-trained models and 66.6 and 63.1\% for tight-trained models on random and tight evaluation pairs, respectively.}
\end{figure}

Earlier analyses that also changed the evaluation grouping showed larger accuracy differences. The fixed-test result establishes a training-grouping effect without that change in test difficulty. The crossed grouping check in Figure~\ref{fig:C3} shows that evaluation construction also affects accuracy, but it does not justify attributing the whole historical difference to a single mechanism. The two readouts use different scales, so their ratio is not an effect-size comparison.

\subsection{Cross-domain agreement and domain-specific prediction}\label{sec:C.4}

Aesthetic appreciation can have both domain-general and domain-specific components \cite{jacobsen2017domains}. PAMELA's reliability-corrected cross-domain direction agreement averages .35 [.30, .39] across the 148 people with finite corrected estimates, while the raw cross-domain cosine averages approximately .074 across domain pairs. Correction and aggregation are performed per pair and person (Appendix~\ref{sec:B.7}), so the corrected mean cannot be recovered by dividing two grand means. It is an agreement estimate, not ``35\% of taste'' or a share of variance.

In the separate crowd-residual ranking task, domain-only directions show no overall advantage over global directions: the paired accuracy difference is \ensuremath{-}.001 [\ensuremath{-}.010, .008]. Higher-depth subgroups have positive point estimates, but these exploratory patterns do not establish a per-context rating threshold, and the unequal-history comparison does not rule out gains from other context-aware estimators or from written profiles.

\subsection{Rating allocation and example selection}\label{sec:C.5}

Within-corpus learning curves improve with training depth on both tasks; the allocation question is whether a short-history diagnostic can identify where additional ratings will help most. The historical curves use different tasks and predictors (Appendix~\ref{sec:B.7}) and do not establish a shared scaling law or a required rating budget for a new person.

The historical allocation replay detects no improvement of its score-guided policy over uniform allocation at average extra-rating budgets of 20, 40, 80 and 120: differences are on the order of .001 with intervals spanning zero, and the score-permuted control gives the same picture. The corrected coverage-versus-random selection replay likewise finds no detectable advantage for the blended personal predictor at 40 training ratings, .0002 [\ensuremath{-}.0045, .0047] across 93 people. Both are policy- and budget-specific nulls. Selecting examples and allocating ratings among people are different interventions, and neither result identifies an optimal elicitation policy.

\subsection{Multiple-direction models and cross-criterion borrowing}\label{sec:C.6}

On TASTE, the tested two- and three-direction models underperform the single direction, at approximately .561 and .550 versus .588. Planted-mode calibration shows that the procedures can recover multiple modes under specified synthetic conditions. The empirical null concerns these models and data; it does not show that people have one taste, or that no method could recover several from similar candidates.

The recorded cross-criterion borrowing extension adds about .008 accuracy on TASTE. The modest size of this increment does not mean that population information is unhelpful in general, since the primary PAMELA predictor already uses a crowd reference. Context, multiple directions and borrowing each need to be evaluated against a precisely stated, information-matched reference.

\subsection{Encoder, estimator and reference sensitivity}\label{sec:C.7}

\begin{figure}[htbp]
\centering
\includegraphics[width=\linewidth,height=.66\textheight,keepaspectratio]{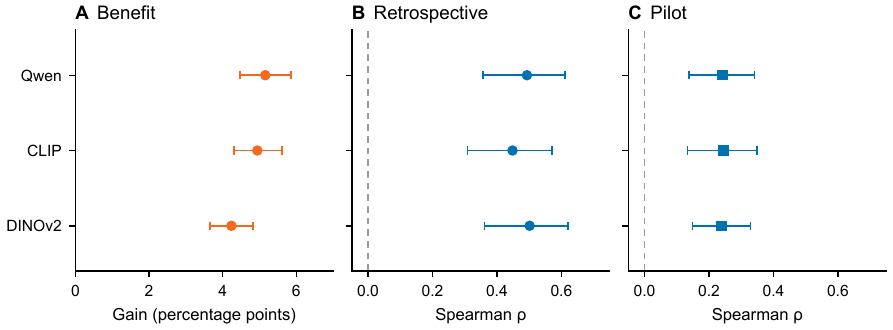}
\caption{Encoder sensitivity on PAMELA. Qwen, CLIP and DINOv2 retain positive personalization gains (A) and retrospective reliability–benefit associations (B) across 152 people. Pilot associations (C) average five streams over 93 people and range from .24 to .25. Whiskers show archived 95\% person-bootstrap intervals. The retrospective and pilot designs differ.}
\label{fig:C4}
\Description{Three aligned forest plots compare Qwen, CLIP and DINOv2. Gains are about 5.2, 4.9 and 4.2 percentage points, retrospective correlations about .49, .45 and .50, and pilot correlations about .24, .25 and .24. The encoder comparison does not establish equivalence.}
\end{figure}

\textbf{Encoders.} Under Qwen, CLIP and DINOv2 features, PAMELA personalization benefit is approximately .052, .049 and .042; the retrospective reliability–benefit associations are .49, .45 and .50; pilot associations range from .24 to .25 (Figure~\ref{fig:C4}). The pattern is robust across the tested representations, which is not the same as invariance to representation choice.

\begin{figure}[htbp]
\centering
\includegraphics[width=\linewidth,height=.66\textheight,keepaspectratio]{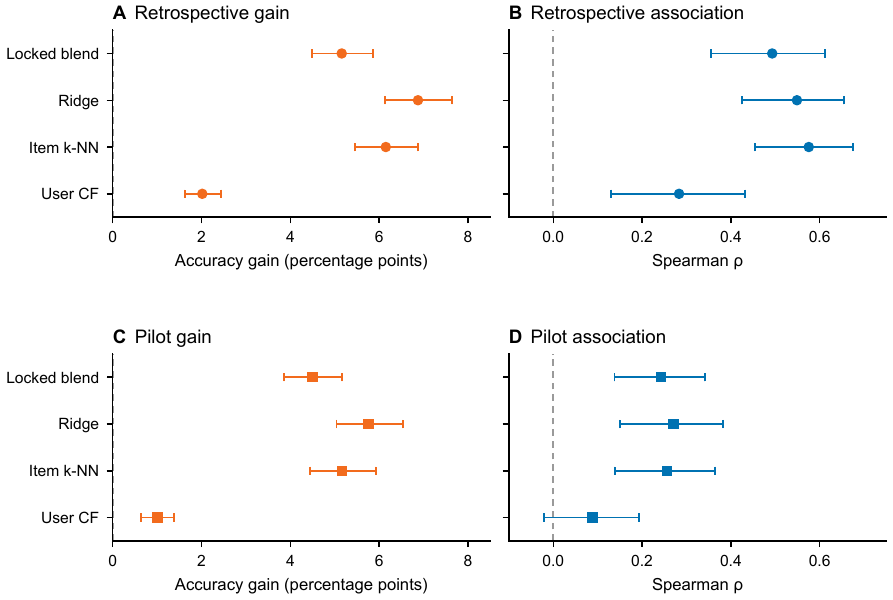}
\caption{Estimator sensitivity on PAMELA. Locked blend, ridge, item k-nearest neighbors and user collaborative filtering are compared on personalization gain over the crowd reference (A, C) and reliability–benefit association (B, D). Retrospective panels (A, B) use 152 people; pilot panels (C, D) use 93 people and average five stream correlations. Whiskers are archived 95\% person-bootstrap intervals. Ridge exceeds the locked blend in predictive benefit; user collaborative filtering has a weak pilot association whose interval spans zero.}
\label{fig:C5}
\Description{Four forest plots compare four estimators in retrospective and pilot designs. Ridge has the largest gain in both designs, approximately 6.9 and 5.8 percentage points. Collaborative filtering has smaller gains and a pilot correlation of .09 with an interval spanning zero. The locked blend is therefore not an upper bound.}
\end{figure}

\textbf{Estimators.} Changing the personal estimator changes attainable benefit. Linear-kernel ridge reaches .069, nearest-image prediction .062 and ratings-based collaborative filtering .020, against .052 for the original direction blend. The locked diagnostic's retrospective associations with these benefits are approximately .55, .58 and .28. The collaborative-filter pilot association is only .09, with an interval spanning zero (Figure~\ref{fig:C5}). The primary .052 is therefore not a performance ceiling, and pilot usefulness is not established for every estimator.

\textbf{Crowd density and history depth.} Crowd thinning weakens the pilot association: approximately .12 with one reference rater per image, .21 with three and .24 with five. The five-rater condition approaches the full-reference result in this replay, without establishing a universal minimum. At a common 40-training/20-hidden budget, shallow-history participants gain .017 [.006, .030] and deeper raters .028 [.020, .036]; the between-group difference is \ensuremath{-}.010 [\ensuremath{-}.024, .004], which establishes neither equivalence nor a reliable group difference.

\textbf{Pair strata and adjustment.} Benefit varies little across crowd-disagreement strata (approximately .046–.054). It is larger for pairs with small crowd margins (.095) than large margins (.017), partly because gain is defined relative to that baseline. Partialling out crowd accuracy leaves a reliability–benefit association of about .51, compared with .49 unadjusted. This sensitivity check addresses one measured dependency; it does not establish a mechanism.

\subsection{Natural-language profile prediction}\label{sec:C.8}

Table~\ref{tab:C1} lists the conditions with their mean accuracies, and Table~\ref{tab:C2} gives every paired contrast.

\textbf{Coverage.} All 58 planned participants completed the evaluation. The run contains 903 valid unique-image descriptions and 174 valid profiles (58 each for P, C and D), every profile passing validation at its first attempt; all 8,120 model judgments and 2,320 numerical predictions are complete and valid, with no unavailable donors and no propagated failures. The 1,160 person/pair slots include 23 tied human judgments, excluded without replacement, leaving 1,137 scored slots per condition. Model judgments repeat these slots across the seven model conditions, so the 8,120 judgments are not independent human observations. Because no output was invalid, the complete-valid-person sensitivity analysis retains all 58 people for every contrast and reproduces Table~\ref{tab:C2} exactly.

\begin{table}[htbp]
\centering\footnotesize\setlength{\tabcolsep}{4pt}
\caption{Conditions and mean pairwise accuracy in the natural-language profile evaluation (58 people). Accuracy weights the two domains equally within person and people equally. Every condition has 58 scored people and no invalid, missing or unavailable pair outputs. V and R use this extension's split and information regime, not the crowd-blended estimates of §\ref{sec:4.1}.}\label{tab:C1}
\begin{tabular}{>{\raggedright\arraybackslash}p{0.30\linewidth}>{\raggedright\arraybackslash}p{0.48\linewidth}>{\raggedleft\arraybackslash}p{0.12\linewidth}}
\toprule
Condition & Personal evidence supplied at prediction & Accuracy \\
\midrule
I — rated-image conditioning & The 40 rated training images, alongside each candidate pair & 61.53\% \\
P — image-derived profile & A written profile synthesized from the training images and ratings & 60.30\% \\
D — description-derived profile & A written profile synthesized from per-image descriptions and the ratings & 60.53\% \\
C — domain-structured image-derived profile & As P, with explicit architecture/landscape organization & 60.57\% \\
G — non-personalized visual prediction & None; the candidate pair only & 55.21\% \\
W — wrong-person image-derived profile & The eligible donor's image-derived profile & 55.35\% \\
WD — wrong-person description-derived profile & The eligible donor's description-derived profile & 54.70\% \\
V — matched numerical direction & A direction fitted to the training ratings on the locked Qwen features & 62.52\% \\
R — matched numerical ridge & Ridge regression fitted to the same features and ratings & 61.83\% \\
\bottomrule
\end{tabular}
\end{table}

\begin{table}[htbp]
\centering\footnotesize\setlength{\tabcolsep}{4pt}
\caption{All paired contrasts in the natural-language profile evaluation. Every contrast pairs the same 58 people. Differences are in percentage points, with 95\% percentile intervals from 10,000 participant-bootstrap resamples, unadjusted for multiple comparisons. The two primary contrasts are the focal contrasts of this exploratory extension, not preregistered confirmatory tests.}\label{tab:C2}
\begin{tabular}{>{\raggedright\arraybackslash}p{0.11\linewidth}>{\raggedright\arraybackslash}p{0.47\linewidth}>{\raggedleft\arraybackslash}p{0.13\linewidth}>{\raggedright\arraybackslash}p{0.21\linewidth}}
\toprule
Contrast & What the contrast tests & Difference & 95\% CI \\
\midrule
D\ensuremath{-}P & Profile construction (primary) & +0.23 & [\ensuremath{-}1.96, +2.37] \\
P\ensuremath{-}I & History-to-profile compression (primary) & \ensuremath{-}1.23 & [\ensuremath{-}4.01, +1.56] \\
\midrule
D\ensuremath{-}I & Description-derived profile versus rated images & \ensuremath{-}1.00 & [\ensuremath{-}3.89, +1.83] \\
C\ensuremath{-}P & Explicit domain organization & +0.27 & [\ensuremath{-}2.10, +2.66] \\
P\ensuremath{-}G & Image-derived profile versus non-personalized control & +5.09 & [+1.81, +8.35] \\
P\ensuremath{-}W & Image-derived profile versus wrong-person profile & +4.96 & [+1.12, +8.87] \\
D\ensuremath{-}G & Description-derived profile versus non-personalized control & +5.32 & [+1.97, +8.51] \\
D\ensuremath{-}WD & Description-derived profile versus wrong-person profile & +5.83 & [+2.23, +9.58] \\
P\ensuremath{-}V & Image-derived profile versus numerical direction & \ensuremath{-}2.21 & [\ensuremath{-}5.38, +0.97] \\
P\ensuremath{-}R & Image-derived profile versus numerical ridge & \ensuremath{-}1.53 & [\ensuremath{-}4.92, +2.00] \\
D\ensuremath{-}V & Description-derived profile versus numerical direction & \ensuremath{-}1.98 & [\ensuremath{-}5.18, +1.29] \\
D\ensuremath{-}R & Description-derived profile versus numerical ridge & \ensuremath{-}1.30 & [\ensuremath{-}4.94, +2.36] \\
\bottomrule
\end{tabular}
\end{table}

\textbf{Execution.} The recorded evaluation invocation took approximately 3.6 hours; preparation and reporting are not included.

\end{spacing}
\end{document}